\documentclass[universe,article,preprint,moreauthors]{Definitions/mdpi}
\usepackage{comment}
\firstpage{1}

\pubvolume{1}
\issuenum{1}
\articlenumber{0}
\pubyear{2026}
\copyrightyear{2026}

\datereceived{}
\daterevised{}
\dateaccepted{}
\datepublished{}

\Title{Twin Stars at 1.4 $M_{\odot}$ from Medium-Dependent Diquark Pairing}

\Author{Dhrubajyoti Rakshit $^{1,}$*\orcidA{} and David Blaschke $^{1,2,3,}$*\orcidB{}}

\AuthorNames{Dhrubajyoti Rakshit and David Blaschke}

\address{%
$^{1}$ \quad Institute of Theoretical Physics, University of Wrocław,
50-204 Wrocław, Poland\\
$^{2}$ \quad Helmholtz-Zentrum Dresden-Rossendorf, 01328 Dresden, Germany\\
$^{3}$ \quad Center for Advanced Systems Understanding (CASUS),
02826 Görlitz, Germany
}

\corres{Correspondence: dhrubajyoti.rakshit@phd.uwr.edu.pl (D.R.); david.blaschke@uwr.edu.pl (D.B.)}

\usepackage[T1]{fontenc}
\usepackage[utf8]{inputenc}

\usepackage{graphicx}
\usepackage{xcolor}
\usepackage{subcaption}

\usepackage{booktabs}
\usepackage{multirow}
\usepackage{array}

\usepackage{siunitx}

\usepackage{newtxtext,newtxmath}

\numberwithin{equation}{section}
\preto{\abstractkeywords}{\nolinenumbers}

\abstract{
The equation of state of dense matter remains a major uncertainty for the structure of neutron stars. We investigate the impact of a baryon chemical potential-dependent color-superconducting pairing gap on hybrid-star properties. Quark matter is described within the Alford--Braby--Paris--Reddy (ABPR) framework, while the hadronic phase is modeled using a nuclear meta-model supplemented by a universal symmetry-energy contribution, and the two phases are joined by a Maxwell construction. The gap consists of three regimes joined by two smooth switch functions. It mimics the medium dependence of diquark pairing and agrees remarkably well with a fit of the effective gap of a non-local chiral quark model with a Gaussian form factor. The gap modifies the stiffness of quark matter and the location of the transition, strongly affecting the mass--radius relation. For a suitable parameter set, the energy-density discontinuity at the transition slightly exceeds the Seidov threshold, so that a disconnected stable hybrid branch appears. The resulting sequence supports twin stars around $1.4\,M_\odot$, reaches masses above $2\,M_\odot$, and enters the $1\sigma$ region of PSR J0740+6620. A parameter-space study shows that these features occur only in a narrow region. These results highlight the role of medium-dependent pairing in hybrid stars.}

\keyword{color superconductivity; quark matter; hybrid stars;
equation of state; pairing gap; twin stars; compact stars}

\begin{document}

\section{Introduction}
Neutron stars provide a unique laboratory for exploring the properties of matter under conditions that cannot be reproduced in terrestrial experiments. With central densities reaching several times the nuclear saturation density, their interiors are expected to host a variety of exotic phases beyond conventional nuclear matter. The determination of the equation of state (EoS) governing such dense matter is therefore one of the central problems in nuclear physics, astrophysics, and quantum chromodynamics (QCD). Recent observations of massive pulsars with masses around $2\,M_\odot$~\cite{Demorest:2010bx,Antoniadis:2013pzd,Cromartie:2019kug,Fonseca:2021wxt}, together with constraints from gravitational-wave measurements of the binary neutron star merger event GW170817 \cite{LIGOScientific:2018hze,LIGOScientific:2018cki} 
and X-ray pulse profile measurements of the ISS-based NICER observatory
\cite{Miller:2026vpr,Riley:2019yda,Miller:2019cac,Miller:2025qfq}, have significantly narrowed the range of viable EoSs while still allowing for the possibility of strong first-order phase transitions in the stellar core \cite{Lattimer:2012nd,Lattimer_2021,Ayriyan:2025rub}.

At sufficiently high baryon densities, owing to the asymptotic freedom property of
Quantum Chromodynamics (QCD)~\cite{Gross:1973id,Politzer:1973fx}, deconfined quark matter is expected to be favored over hadronic matter~\cite{Fukushima:2010bq,Oertel:2016bki}.  Since quarks experience an attractive interaction in the color-antitriplet channel, this entails at sufficiently high density and low temperatures the formation of Cooper pairs near the Fermi surface and the emergence of color superconductivity~\cite{Alford:1997zt,Rapp:1997zu}. Depending on the density and quark composition, several pairing patterns have been proposed, including the two-flavor color-superconducting (2SC) and color-flavor-locked (CFL) phases \cite{Alford:1998mk,Alford:2007xm}. 
It has been found \cite{Zdunik:2012dj,Contrera:2022tqh} that color superconducting quark matter phases are well described by constant speed of sound (CSS) models.
The presence of color-superconducting condensates modifies the thermodynamic properties of quark matter and consequently influences the structure and observable properties of compact stars \cite{Alford:2007xm,Blaschke:2022egm}.

Although microscopic approaches such as the Nambu--Jona-Lasinio model 
\cite{Buballa:2003qv,Anglani:2013gfu}, Dyson--Schwinger equations \cite{Blaschke:1998md,Nickel:2006vf} and the self-consistent T-matrix approach \cite{Maslov:2026wuf}
generally predict that the pairing gap depends on the thermodynamic state of the system \cite{Alford:2007xm}, many phenomenological quark matter equations of state employ a constant pairing gap for simplicity \cite{Alford:2004pf}. While this approximation captures the qualitative effects of color superconductivity, it neglects the evolution of pairing correlations with increasing density and limits the flexibility of the resulting EoS. Since the pairing gap contributes directly to the pressure and energy density of quark matter, its density dependence can substantially alter the stiffness of the EoS, the location of the hadron--quark phase transition, and the stability of hybrid-star configurations \cite{Blaschke:2022egm,Ivanytskyi:2022bjc}.

A particularly intriguing consequence of a strong first-order phase transition is the possible existence of a disconnected stable branch of compact stars, commonly referred to as the third family of compact stars \cite{Gerlach:1968zz}. A subsequence of stars belonging to this branch possesses the same gravitational mass as a subsequence of stars on the second family branch of neutron stars, but different radii. This phenomenon has been given the name of mass twins \cite{Glendenning:1998ag}.
For detailed investigations of mass-twin models, see, e.g., 
\cite{Blaschke:2013ana,Benic:2014jia,Bejger:2016emu,Alvarez-Castillo:2016oln,Alvarez-Castillo:2017qki,Alford:2017qgh,Alvarez-Castillo:2018pve}. The emergence of such configurations depends sensitively on the properties of the phase transition and the stiffness of both hadronic and quark matter \cite{Alford:2013aca,Seidov1971}. 
In Ref. \cite{Paschalidis:2017qmb} a comparative study of twin hybrid stars and their universal I-Love-Q relation with multi-plytrope and multi-CSS EoS has been performed.
Consequently, understanding how microscopic features such as color-superconducting pairing influence the EoS is essential to assess the existence of twin stars and to interpret current and future astrophysical observations \cite{Miller:2025qfq,Miller:2019cac,Miller:2026vpr,Dittmann:2024mbo,Bauswein:2017vtn,LIGOScientific:2018hze,PhysRevLett.120.172703}.

In this work, we investigate the effects of a baryon chemical potential--dependent color-superconducting pairing gap within the phenomenological Alford--Braby--Paris--Reddy (ABPR) quark matter model \cite{Alford:2004pf}. Instead of assuming a constant pairing gap, we introduce a medium-dependent parameterization that evolves smoothly with the baryon chemical potential, allowing the stiffness of quark matter to change dynamically as the density increases. The hadronic phase is described by a meta-model \cite{Margueron:2017eqc,Margueron:2017lup}, while the hadron--quark phase transition is obtained by performing a Maxwell construction. The resulting hybrid equations of state are employed to solve the Tolman--Oppenheimer--Volkoff equations \cite{Tolman:1939jz,Oppenheimer:1939ne}, enabling a systematic study of the mass--radius relation, the speed of sound, and the conditions required for the emergence of third-family compact stars.

\section{Hadronic Matter}
\label{sec:hadronic}

The hadronic phase is described within the metamodeling (MM) framework for dense
nuclear matter developed in Refs.~\cite{Margueron:2017eqc,Margueron:2017lup}.
This framework provides a flexible
parameterization of the nuclear equation of state around saturation density by
expanding the energy per nucleon in terms of empirical nuclear matter parameters.
It reproduces the known properties of symmetric nuclear matter while
allowing a systematic exploration of the uncertainties associated with higher-order
empirical coefficients.

To improve the description of neutron-rich matter at supranuclear densities, the
Universal Symmetry Energy Contribution (USEC) proposed in
Ref.~\cite{Blaschke:2016lyx} is incorporated into the metamodeling framework.
The additional symmetry-energy contribution generalizes the isospin asymmetry contribution to the binding energy per nucleon in the form of a parameterization function. Consequently, the resulting hadronic equation of state remains compatible
with present nuclear physics and astrophysical constraints.

The total energy per nucleon is thus written as

\begin{equation}
E_{\rm tot}(n_B)=m_N+E_0(n_B)+S^{U}(n_B),
\label{eq:Etot}
\end{equation}

where $n_B$ is the baryon number density, $m_N$ is the nucleon mass, $E_0(n_B)$ denotes the isoscalar contribution,
and $S^{U}(n_B)$ is the USEC describing the isovector sector under charge neutrality and 
$\beta$-equilibrium.

The isoscalar energy is expanded around the nuclear saturation density $n_0$ with

\begin{equation}
x=\frac{n_B-n_0}{3n_0},
\end{equation}

leading to

\begin{equation}
E_0(n_B)=E_0^{\rm sat}
+\frac{K_0}{2}x^2
+\frac{J_0}{6}x^3,
\label{eq:E0}
\end{equation}

where $E_0^{\rm sat}$ is the binding energy at saturation, while
$K_0$ and $J_0$ denote the incompressibility and skewness parameters,
respectively. We employ $n_0 = 0.15~\mathrm{fm}^{-3}$~\cite{Blaschke:2016lyx}.

\subsection{\textbf{Universal Symmetry Energy Contribution}}

Following Ref.~\cite{Blaschke:2016lyx}, the isovector part of the hadronic
equation of state is described by a universal symmetry-energy contribution
(USEC), which is added to the symmetric-matter meta-model energy per nucleon. 

We
parameterize it as
\begin{equation}
S^{U}(n_B)=
S_*\,
\frac{x'^{1/3}+e^{y}\,x'^{2/3}}
{1+e^{y}} \qquad \text{with} \qquad x'=\frac{n_B}{n_*}
\label{eq:USEC}
\end{equation}
and
\begin{equation}
y=-2\alpha\left(x'-1\right)=-2\alpha\,\frac{n_B-n_*}{n_*}.
\label{eq:switch_usec}
\end{equation}

Here, $n_*=0.105~\mathrm{fm}^{-3}$ is the density at which the nuclear symmetry
energy is most accurately constrained by the analysis of isobaric analog
states (IAS) performed by Danielewicz and Lee~\cite{Danielewicz:2013upa}. The
USEC is further motivated by the requirement that the proton fraction in
$\beta$-equilibrated neutron-star matter remain consistent with the direct Urca
constraint~\cite{Klahn:2006ir,Blaschke:2016lyx}. This leads to an almost universal high-density behavior of the
isovector contribution to the equation of state~\cite{Blaschke:2016lyx}.

Equation~\eqref{eq:USEC} interpolates between two power laws. The factor $e^{y}$
weights the $x'^{2/3}$ term relative to the $x'^{1/3}$ term. Below $n_*$ we have
$y>0$, and the $x'^{2/3}$ term dominates. Above $n_*$, $y$ changes sign, the
$x'^{2/3}$ term is progressively suppressed, and the asymptotic $x'^{1/3}$
dependence takes over. Interaction effects in the isovector channel gradually
weaken as the density increases, which is why this softer growth emerges at high
density.

The dimensionless parameter $\alpha$ sets how sharply $S^{U}(n_B)$ moves from the low-density
$n_B^{2/3}$ behavior to the high-density $n_B^{1/3}$ behavior. A large $\alpha$ produces an abrupt change of slope around $n_*$. %In combination with the meta-model, such an abrupt change produces a pressure that decreases with density just below saturation.
We therefore tune $\alpha$ so that the transition is
smooth rather than sharp and adopt $\alpha=0.516$, for which the $x'^{2/3}$ term
fades out gradually over a broad density range, up to about $2n_0$.

\begin{figure}[htbp]
\centering
\includegraphics[width=0.7\linewidth]{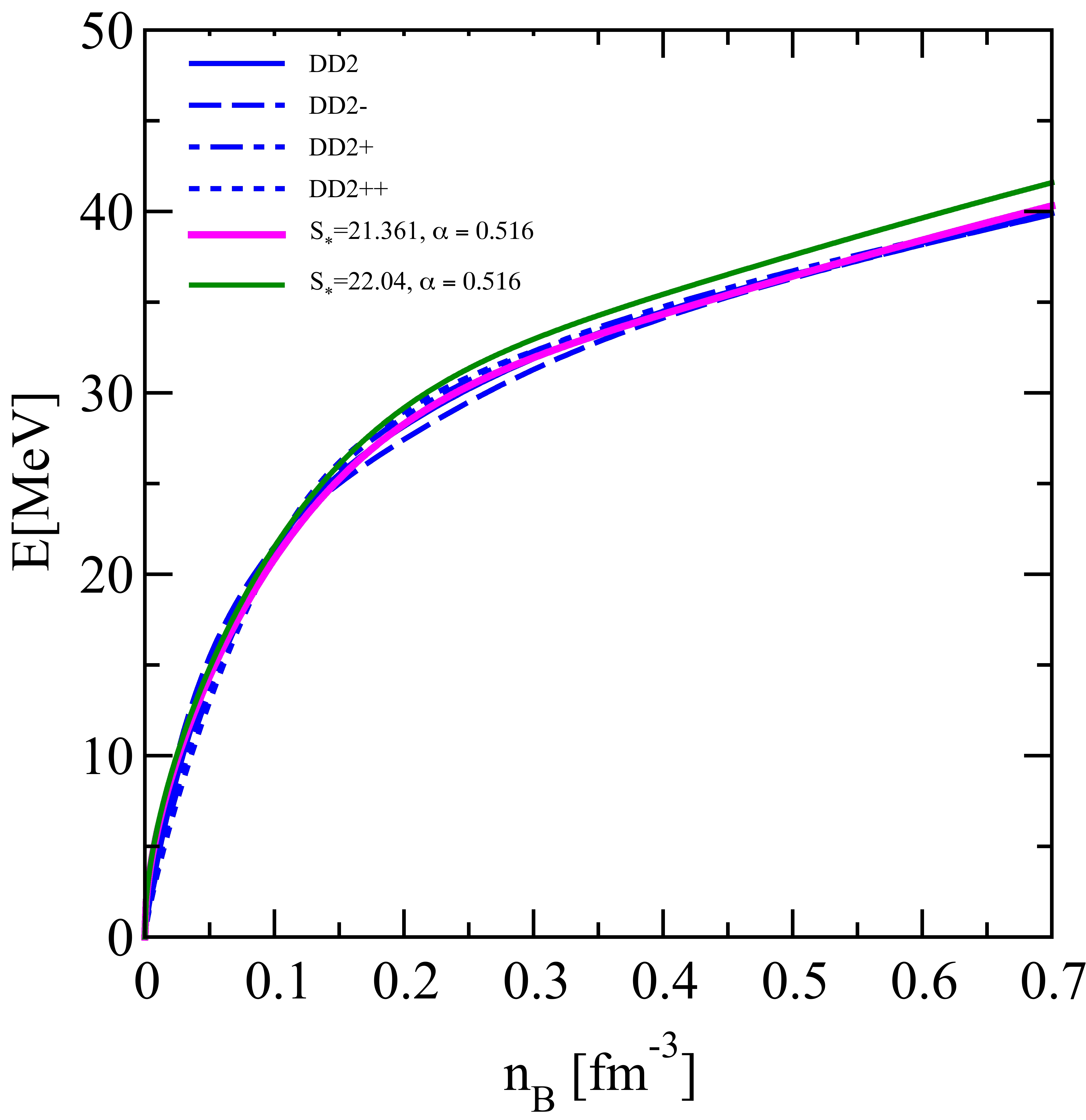}
\caption{ \small
Comparison of the isovector contributions of different DD2-type models to the USEC ($S^U(n_B)$). The magenta curve is employed in the current work. Adapted from Ref.~\cite{Blaschke:2016lyx}.
}
\label{fig:USEC_energy_curves}
\end{figure}

The parameter $S_*$ is the symmetry energy contribution at the reference density $n_*$, as constrained by the IAS analysis~\cite{Danielewicz:2013upa}, which yields $S_*=22.04~\mathrm{MeV}$~\cite{Blaschke:2016lyx}.
With the smooth switch fixed by $\alpha=0.516$, however, this value places the USEC curve above the DD2~\cite{Typel:2009sy} isovector contribution over the entire density range (see Fig.~\ref{fig:USEC_energy_curves}). We therefore adopt the slightly lower value $S_*=21.361~\mathrm{MeV}$, which follows the full density dependence of the DD2 isovector contribution instead of matching only the single point at $n_*$.

In Fig.~\ref{fig:USEC_energy_curves}, the blue curves correspond to the isovector contribution of DD2-type models. The green curve uses the value of $S_*$ derived in Ref.~\cite{Blaschke:2016lyx}. However, for the present set, a fit based on it deviates from the DD2 isovector contribution beyond saturation. The magenta curve presents a better choice that corresponds to DD2 over a much larger span of densities and is what the current model uses.

\begin{figure}[h!]
\centering
\includegraphics[width=1.0\linewidth]{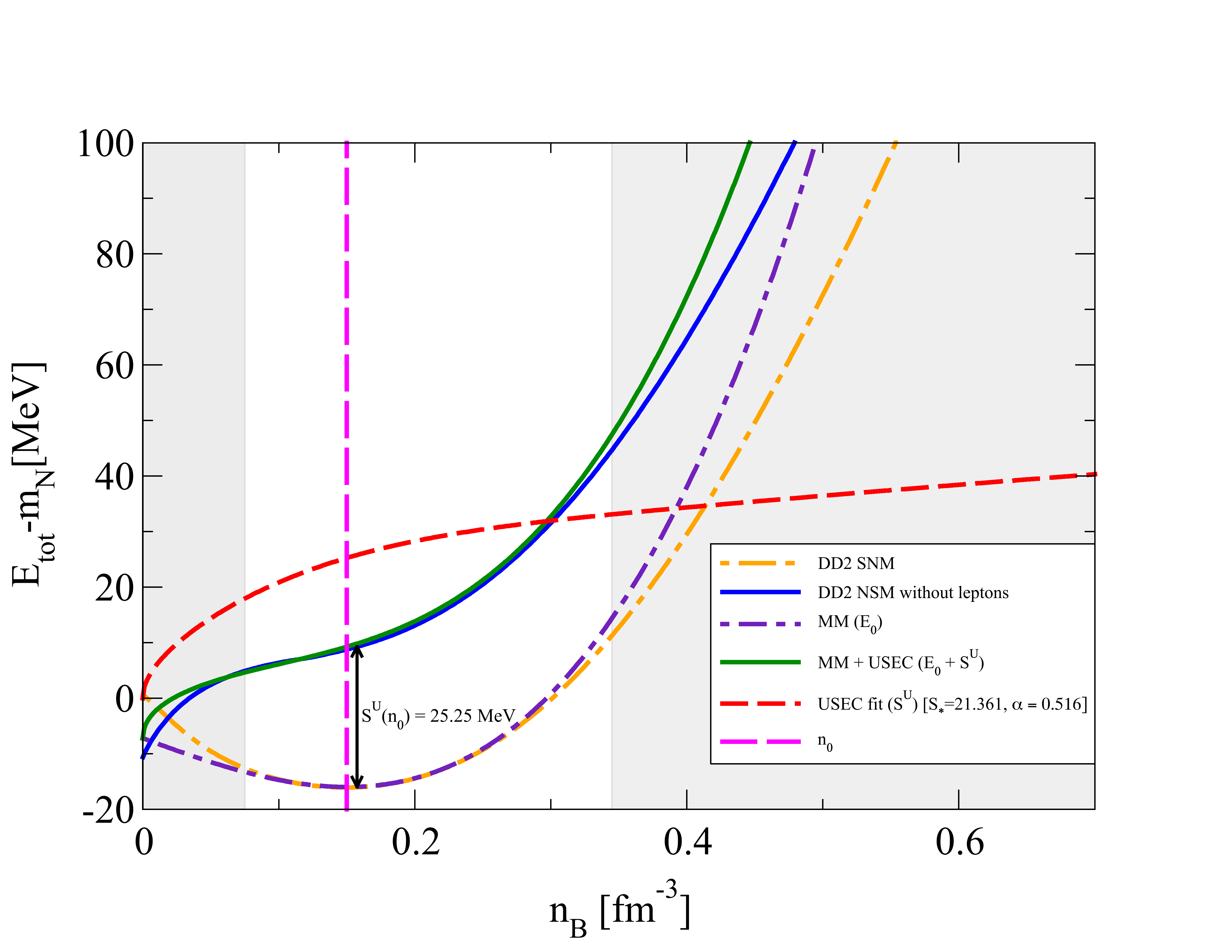}
\caption{\small
Energy per nucleon $E_{\rm tot}-m_N$ as a function of baryon density. The isoscalar
metamodeling contribution $E_0(n_B)$ (purple dash-dotted) is compared with DD2 symmetric
nuclear matter (orange dash-dotted), and the red dashed curve is the Universal Symmetry Energy Contribution $S^{U}(n_B)$ with $S_*=21.361$~MeV and $\alpha=0.516$. The sum MM\,+\,USEC, $E_0(n_B)+S^{U}(n_B)$ (green), which
represents the hadronic neutron-star matter equation of state used in the present work, is
compared with DD2 neutron-star matter without leptons (blue). The vertical magenta dashed line marks the nuclear saturation density $n_0$, where the
black arrow indicates $S^{U}(n_0)=25.25~\mathrm{MeV}$, the difference between MM\,+\,USEC
and the meta-model at $n_0$. The white window shows the density range, from $0.5\,n_0$ (left) to
$2.31\,n_0$ (right), in which MM\,+\,USEC enters
the stellar models.}
\label{DD2_Comparison}
\end{figure}

The USEC is a fit and not a separate model. It is added so that the meta-model energy per nucleon plus $S^{U}(n_B)$ reproduces the energy per nucleon of $\beta$-equilibrated (neutron-star) DD2 matter. Since leptons do not couple to the isovector $\rho$ meson and only fix the proton fraction through charge neutrality and $\beta$ equilibrium, their energy is not included within the DD2 isovector sector. Correspondingly, MM\,+\,USEC is compared with
DD2 neutron-star matter without leptons (see Fig.~\ref{DD2_Comparison}).

The pressure, energy density, and baryon chemical potential are then obtained
from the standard zero-temperature thermodynamic relations on a grid in the baryon number density $n_B$,

\begin{align}
\varepsilon(n_B) &= n_BE_{\rm tot}(n_B),
\label{eq:eps_had}\\
P(n_B) &= n_B^2\frac{dE_{\rm tot}(n_B)}{dn_B},
\label{eq:P_had}\\
\mu_B &= \frac{\varepsilon(n_B)+P(n_B)}{n_B} = E_{\rm tot}(n_B) + \frac{P(n_B)}{n_B},
\label{eq:mu_had}\\
\varepsilon(\mu_B) &=\mu_B n_B(\mu_B) - P(\mu_B),
\label{eq:eps_had_muB}
\end{align}

which provide the hadronic branch employed in the Maxwell construction.

The pressure defined by Eq.~\eqref{eq:P_had} constitutes the hadronic branch
used in the construction of the hybrid equation of state. The present parameterization is expected to provide a reliable
description of hadronic matter up to densities of approximately
$2\,n_0$~\cite{Margueron:2017eqc,Margueron:2017lup}, beyond which theoretical uncertainties become increasingly significant. In our hybrid equation of state the hadronic phase ends at $2.31\,n_0$, only slightly beyond this nominal range.

Figure~\ref{DD2_Comparison} illustrates the individual contributions entering the
hadronic equation of state. The purple curve represents the meta-model. As expected, the binding energy exhibits a minimum at the
nuclear saturation density $n_0$, reflecting the equilibrium configuration of bulk nuclear matter. It reproduces the behavior of DD2 symmetric nuclear matter (SNM, orange) very well up to about $2\,n_0$, and becomes stiffer than DD2 at higher densities as a consequence of the large skewness $J_0$.

The red dashed curve denotes the Universal Symmetry Energy Contribution
$S^{U}(n_B)$, which accounts for the isovector component of neutron-star matter.
The symmetry energy contribution reflects the energetic cost of
maintaining neutron-rich matter and at saturation it amounts to $S^{U}(n_0)=25.25$~MeV.

The green curve shows the binding energy per nucleon obtained by combining the
isoscalar and isovector contributions, given by $E_{\rm tot} - m_N$ from Eq.~\eqref{eq:Etot}, which
represents the hadronic equation of state employed throughout this work.
Near saturation density the behavior is dominated by the isoscalar sector,
whereas at higher densities the increasing symmetry-energy contribution
provides an increasingly important fraction of the binding energy. This curve reproduces the behavior of DD2 neutron star matter without leptons (blue) to within about 1~MeV up to $2\,n_0$.

\subsection{\textbf{Crust and Low-Density Matching}}
\label{sec:crust}
At low densities the homogeneous meta-model does not describe the inhomogeneous matter of the neutron-star crust. We therefore use the SLy4 equation of state~\cite{Douchin:2001sv}, whose crust--core transition lies at $n_B\simeq0.076$~fm$^{-3}$, i.e.\ at about $0.5\,n_0$. The crust is matched to MM\,+\,USEC at this density.

\begin{comment}
At $0.5\,n_0$, however, the two descriptions do not give the same pressure: SLy4 yields $P=0.325$~MeV\,fm$^{-3}$, while MM\,+\,USEC gives $0.354$~MeV\,fm$^{-3}$. A direct switch between the two tables would therefore produce either a jump in the pressure or a kink in $P(\varepsilon)$, i.e.\ a discontinuity in the speed of sound. To avoid this, the switch is made smooth. SLy4 is used below $0.2\,n_0$, MM\,+\,USEC above $0.8\,n_0$, and in between, for $28.2\leq\varepsilon\leq113.6$~MeV\,fm$^{-3}$, the pressure is given by a cubic Hermite polynomial in $\varepsilon$. This polynomial matches $P$ and $c_s^2=dP/d\varepsilon$ of SLy4 at the lower end and of MM\,+\,USEC at the upper end. The matching window is centered on the crust--core density $0.5\,n_0$, and both the pressure and the speed of sound remain continuous and monotonic across it.
\end{comment}
All stellar sequences in this work are computed with this crust included. Since the pressures in the matching region stay below 1~MeV\,fm$^{-3}$, i.e.\ about 2\% of the transition pressure $P_c$, the matching affects only the outer layers of the stars and not the phase transition or the twin-star structure.

\section{Quark Matter}
\label{sec:quark}
Direct calculations of QCD at high baryon density and low temperature remain
challenging because lattice QCD suffers from the well-known sign problem in this
regime~\cite{deForcrand:2010ys}. Consequently, phenomenological models continue to play an important role
in investigating the possible existence of deconfined quark matter inside
neutron stars~\cite{Fukushima:2010bq,Oertel:2016bki}. Such models aim to capture
the essential thermodynamic properties of dense quark matter while remaining
sufficiently simple for astrophysical applications.

In the present work, we employ the phenomenological equation of state proposed by
Alford, Braby, Paris, and Reddy (ABPR)~\cite{Alford:2004pf}. The model describes
cold deconfined quark matter as a relativistic Fermi gas supplemented by
effective corrections accounting for perturbative QCD interactions, confinement,
and color-superconducting pairing. Unlike the original formulation, where the
pairing gap is treated as a constant, we introduce a medium-dependent pairing
gap whose construction is described in the following subsection.

\subsection{\textbf{ABPR Equation of State}}

Within the ABPR framework, the pressure of cold quark matter is written as

\begin{equation}
P_{\rm Q}(\mu_B)
=
\frac{a_4}{108\pi^2}\mu_B^4
+
\frac{\Delta^2(\mu_B)\mu_B^2}{3\pi^2}
-
B,
\label{eq:ABPR}
\end{equation}

where $\mu_B$ denotes the baryon chemical potential,
$B$ is the effective bag constant,
$a_4=1-2\alpha_s/\pi$ accounts phenomenologically for perturbative QCD corrections
to first order in the strong coupling constant $\alpha_s$,
and $\Delta(\mu_B)$ is the color-superconducting pairing gap.

The first term corresponds to the kinetic contribution of relativistic quarks
modified by residual strong-interaction effects. 
The limit $a_4=1$ corresponds to a neglect of the perturbative QCD corrections, whereas
smaller values effectively account for them by reducing
the pressure generated by the quark phase at a given value of the baryon chemical potential. The second term represents the
additional pressure arising from diquark pairing, while the bag constant~\cite{Johnson:1975zp} shifts
the pressure downward and stands for the effective pressure of the non-perturbative QCD vacuum required for quark deconfinement.

The baryon number density is obtained from the thermodynamic relation

\begin{equation}
n_B(\mu_B)
=
\frac{\partial P_{\rm Q}}{\partial\mu_B},
\label{eq:nq}
\end{equation}

which yields

\begin{equation}
n_B(\mu_B)
=
\frac{a_4}{27\pi^2}\mu_B^3
+
\frac{2\Delta^2(\mu_B)\mu_B}{3\pi^2}
+
\frac{2\Delta(\mu_B)\mu_B^2}{3\pi^2}
\frac{d\Delta}{d\mu_B}.
\label{eq:nqfull}
\end{equation}

The equation of state is evaluated on a grid in $\mu_B$, and the energy density follows from

\begin{equation}
\varepsilon_{\rm Q}(\mu_B)
=
\mu_B n_B(\mu_B)
-
P_{\rm Q}(\mu_B),
\label{eq:eps_quark}
\end{equation}

thereby completing the thermodynamic description of the quark phase.

The bag constant is treated as a
free parameter that aids in determining the onset of deconfinement through the Maxwell
construction described below in Sec.~\ref{sec:maxwell}.

\subsection{\textbf{Medium-Dependent Color-Superconducting Pairing Gap}}
\label{sec:medium_gap}

The pairing gap in color-superconducting quark matter is not expected to be an
arbitrary constant over the entire range of chemical potentials relevant to
compact stars. In microscopic descriptions, the pairing interaction is sensitive
to the momentum structure of the underlying quark--quark interaction and hence
to the thermodynamic state of the system. In particular, non-local quark models~\cite{Blaschke:2022egm}
naturally generate a momentum-dependent pairing interaction, which translates
into a non-trivial effective pairing gap when the microscopic equation of state is
mapped onto a phenomenological description such as the ABPR model
\cite{Alford:2007xm}.

Blaschke et al. demonstrated this connection by comparing the ABPR
description of color-superconducting quark matter with a non-local
Nambu--Jona-Lasinio (nlNJL) model~\cite{Blaschke:2022egm}. The non-locality of the
interaction generates a momentum dependence of the diquark pairing gap in the
microscopic model. When translated into the effective ABPR description, this
behavior can be represented by an effective gap in the
density regime relevant for hybrid stars. The study further showed that the effective gap exhibits a
square-root-like onset with increasing chemical potential, followed by a
pronounced decrease at larger $\mu_B$ associated with the running of the
diquark coupling~\cite{Blaschke:2022egm}. This characteristic rise-and-fall
behavior provides the physical basis for the pairing structure adopted in this work. 

We therefore introduce a
continuous function of the baryon chemical potential, $\Delta \equiv \Delta(\mu_B)$,
which is constructed to reproduce the qualitative behavior of the
microscopically inspired result. The parameterization employs two smooth switching
functions that separate three regimes of rise, stability and subsequent fall-off of the pairing gap. 

The medium-dependent pairing gap is constructed from three phenomenological
branches representing the successive density regimes of quark matter. The
low-density soft branch is parameterized as
\begin{equation}
    \Delta_{\mathrm{soft}}^{2}(\mu_B)
    =
    \Delta_0
    \frac{(\mu_B-\mu_0)}
    {1+(\mu_B/\mu_1)^k}, \qquad \mu_B > \mu_0
\label{eq:Delta_soft}
\end{equation}
where $\Delta_0$ sets the overall pairing scale, $\mu_0$ determines the onset
of pairing, $\mu_1$ controls the saturation scale, and $k$ determines the
sharpness of the turnover. This continuous function exhibits a square-root-like behavior. At intermediate chemical potentials, the pairing
gap is represented by a constant stiff branch,
\begin{equation}
    \Delta_{\mathrm{stiff}}^{2}(\mu_B)=\Delta_C^2,
\label{eq:Delta_stiff}
\end{equation}
where $\Delta_C$ controls the strength of pairing in this regime. This is similar to the original ABPR prescription~\cite{Alford:2004pf}. Finally, the
high-density asymptotic branch is required to satisfy
\begin{equation}
    \Delta_{\mathrm{asymp}}^{2}(\mu_B)
    \longrightarrow 0,
    \qquad \mu_B\rightarrow\infty ,
\label{eq:Delta_asymp}
\end{equation}
reflecting the gradual suppression of pairing as the system approaches the
weakly interacting, asymptotically free regime. The weak-coupling parameterization developed by Son and subsequently
studied by Sch\"afer and Wilczek exhibits a qualitatively similar suppression of pairing at high chemical potentials, with
$\Delta/\mu_B\to0$ in the asymptotic regime
\cite{PhysRevD.59.094019,PhysRevD.60.114033}. This weak-coupling result therefore provides a physical motivation for the asymptotic fall-off of the pairing gap used in this parameterization. 

The three branches are connected
by two smooth switching functions, which yield a continuous effective pairing
gap $\Delta(\mu_B)$ evolving from the soft branch through the stiff regime to
the asymptotic high-density limit.

The construction is inspired by the interpolation scheme employed
by Alvarez-Castillo et al.~\cite{Alvarez-Castillo:2018pve} and Blaschke et al.~\cite{Blaschke:2020qqj}, where hyperbolic tangent functions are used to provide a smooth transition between different regimes.

The transition between the different branches is controlled by the functions
\begin{equation}
    f_i(\mu_B)
    =
    \frac{1}{2}
    \left[
        1+
        \tanh\left(
        \frac{\mu_B-\mu_{si}}{W_i}
        \right)
    \right],
    \qquad i=1,2
    \label{eq:switching_function}
\end{equation}
where $\mu_{si}$ denotes the chemical potential at which the corresponding
switch takes place, while $W_i$ determines the width of the transition. The
hyperbolic tangent provides a continuous interpolation between zero and one,
ensuring that the relative contribution of the individual pairing branches
changes smoothly with increasing chemical potential.

Using these switching functions, the weights assigned to the three branches
are defined as
\begin{align}
    w_{\mathrm{soft}}(\mu_B) &=
    1-f_1(\mu_B),
    \label{eq:w_soft}\\
    w_{\mathrm{stiff}}(\mu_B) &=
    f_1(\mu_B)\left[1-f_2(\mu_B)\right],
    \label{eq:w_stiff}\\
    w_{\mathrm{asymp}}(\mu_B) &=
    f_1(\mu_B)f_2(\mu_B).
    \label{eq:w_asymp}
\end{align}

\begin{figure}[H]
    \centering
    \includegraphics[width=0.8\textwidth]{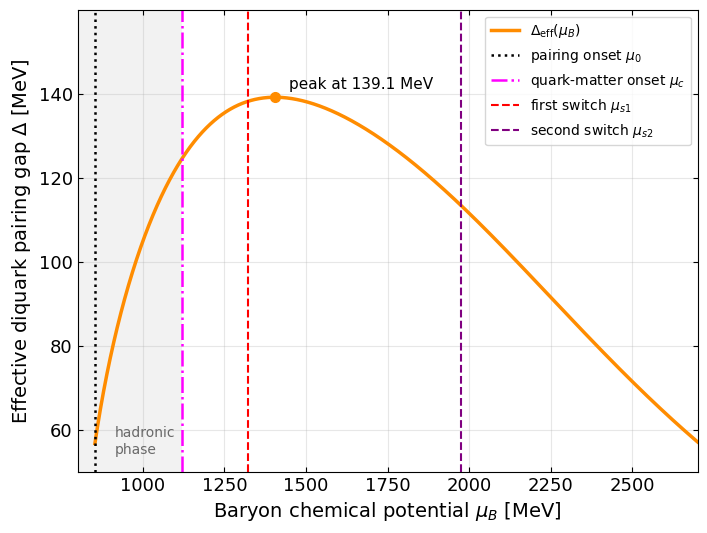}
    \caption{\small Effective diquark pairing gap $\Delta(\mu_B)$ as a
    function of baryon chemical potential. The dotted black line indicates the
    pairing onset $\mu_0$, while the dashed lines indicate the first and second
    switching points, $\mu_{s1}$ and $\mu_{s2}$, respectively. The magenta dash-dotted line marks the quark-matter onset $\mu_c$; the shaded region below it is the hadronic phase. The gap reaches its maximum of $139.1~\mathrm{MeV}$ at $\mu_B\simeq1405~\mathrm{MeV}$.}
    \label{fig:effective_gap}
\end{figure}

By construction, these weights satisfy the normalization condition
\begin{equation}
    w_{\mathrm{soft}}(\mu_B)
    +
    w_{\mathrm{stiff}}(\mu_B)
    +
    w_{\mathrm{asymp}}(\mu_B)
    =1,
    \label{eq:weight_normalization}
\end{equation}
so that the effective pairing gap, shown in Fig.~\ref{fig:effective_gap}, can be written as
\begin{equation}
    \Delta^2(\mu_B)=w_{\mathrm{soft}}(\mu_B)\Delta_{\mathrm{soft}}^2(\mu_B)+ w_{\mathrm{stiff}}(\mu_B)\Delta_{\mathrm{stiff}}^2(\mu_B) + w_{\mathrm{asymp}}(\mu_B)\Delta_{\mathrm{asymp}}^2(\mu_B)~.
    \label{eq:effective_gap}
\end{equation}

For $\mu_B\ll\mu_{s1}$, the first switching function satisfies
$f_1\simeq0$, and the effective gap is therefore dominated by the soft
branch. As $\mu_B$ increases through the first switching region, the soft
contribution decreases while the stiff contribution becomes increasingly
important. The second switching function subsequently transfers the weight
from the stiff branch to the asymptotic branch at larger chemical potentials.
This effective gap is the gap $\Delta(\mu_B)$ that enters Eqs.~\eqref{eq:ABPR} and \eqref{eq:nqfull}.

\begin{figure}[htbp]
    \centering
    \includegraphics[width=0.8\textwidth]{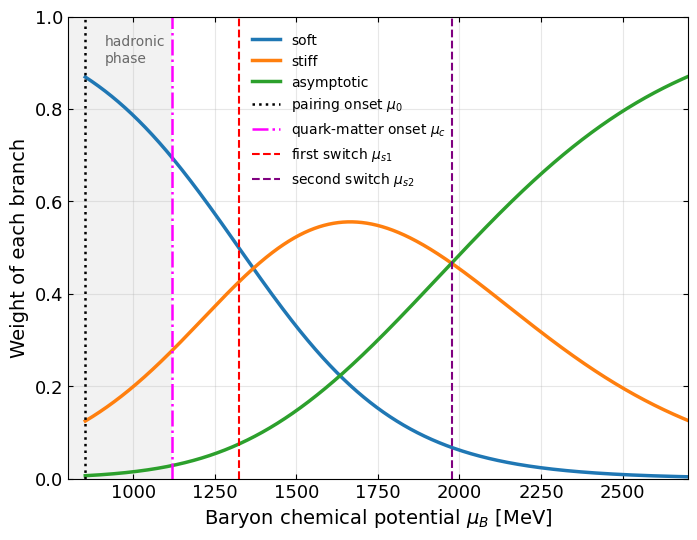}
    \caption{\small Weights of the three branches of the effective pairing gap as functions of the baryon chemical potential. The soft branch (blue) dominates from the pairing onset up to $\mu_B\simeq1368$~MeV. The stiff branch (orange) then dominates in the intermediate range up to the second switch, reaching its maximum weight of $0.56$ at $\mu_B\simeq1665$~MeV, and the asymptotic branch (green) becomes dominant at higher baryon chemical potentials. The dotted black line indicates the pairing onset $\mu_0$, the magenta dash-dotted line the quark-matter onset $\mu_c$, and the red and purple dashed lines the first and second switching points $\mu_{s1}$ and $\mu_{s2}$. The shaded region below $\mu_c$ corresponds to the hadronic phase as it lies before the onset of quark matter.}
    \label{fig:switching_weights}
\end{figure}

An important feature of this construction is that the stiff branch is
restricted to the intermediate region between the two switching functions.
Thus, it does not replace the soft branch abruptly or remain dominant over an
extended range of chemical potentials, as is evident from Fig.~\ref{fig:switching_weights}. Instead, the three branches remain
smoothly connected, allowing the effective pairing gap to reproduce the
characteristic rise and subsequent fall-off of the pairing strength while
retaining a flexible phenomenological parameterization matching physical scenarios.

\begin{figure}[h!]
    \centering
    \includegraphics[width=0.85\textwidth]{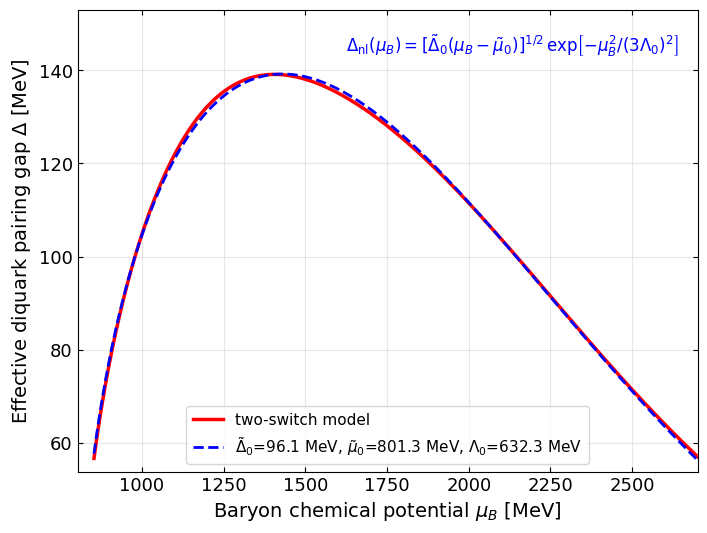}
    \caption{\small Comparison of the effective diquark pairing gap obtained from
    the present two-switch parameterization (red solid line) with the
    functional form of Eq.~\eqref{eq:gaussian_gap} (blue dashed line), using
    $\tilde\Delta_0=96.1~\mathrm{MeV}$, $\tilde\mu_0=801.3~\mathrm{MeV}$, and
    $\Lambda_0=632.3~\mathrm{MeV}$.}
    \label{fig:gap_comparison}
\end{figure}

As is evident from Fig.~\ref{fig:effective_gap}, the pairing gap peaks at $139.1$~MeV and then falls off as the asymptotic branch starts to have a significant contribution. 
The scale of the gap and the range of the baryon chemical potential agree well with the findings of Blaschke et al.~\cite{Blaschke:2022egm}.

Figure~\ref{fig:gap_comparison} compares the effective pairing gap obtained
from the present two-switch parameterization with the functional form used by
Blaschke et al.~\cite{Blaschke:2022egm} to represent the characteristic
density-dependent pairing-gap behavior. The latter is given by
\begin{equation}
    \Delta_{\rm nl}(\mu_B)
    =
    \left[
        \tilde\Delta_0(\mu_B-\tilde\mu_0)
    \right]^{1/2}
    \exp\left[
        -\frac{\mu_B^2}{(3\Lambda_0)^2}
    \right],
    \label{eq:gaussian_gap}
\end{equation}
where $\tilde\Delta_0$ sets the overall magnitude, $\tilde\mu_0$ determines the onset of
pairing, and $\Lambda_0$ controls the scale of the high-$\mu_B$ suppression. The square-root factor produces the characteristic rapid increase after the
pairing onset, while the Gaussian factor originates from the non-locality of the chiral quark model used in Ref.~\cite{Blaschke:2022egm} and progressively suppresses the gap at
larger chemical potentials.

For the comparison shown in Fig.~\ref{fig:gap_comparison}, the parameters
$\tilde\Delta_0=96.1~\mathrm{MeV}$, $\tilde\mu_0=801.3~\mathrm{MeV}$, and
$\Lambda_0=632.3~\mathrm{MeV}$ were obtained from a least-squares fit of Eq.~\eqref{eq:gaussian_gap} to the two-switch gap. 
The result of the non-local model parameterization reproduces remarkably well 
the two-switch parameterization with its 
rise-and-fall behavior that provides a continuous
phenomenological construction in terms of distinct soft, stiff, and asymptotic branches.

The striking agreement between the two curves provides the physical
motivation for the present two-switch construction. In particular, the
parameterization closely mimics the characteristic behavior of the effective
pairing gap obtained in the non-local treatment of Blaschke et al.~\cite{Blaschke:2022egm}.
The same shape of a chemical-potential-dependent diquark pairing gap has also been obtained recently within the self-consistent T-matrix approach~\cite{Maslov:2026wuf}, as can be concluded from the behavior of the critical temperature which is shown in that work and which is connected with the gap by the BCS relation $T_c\simeq0.57\,\Delta(T=0)$~\cite{Bardeen:1957mv}.

Thus, while the present construction is purely phenomenological and
does not constitute a microscopic derivation of the pairing gap, it captures
the essential density dependence of the results from established microscopic approaches through a simple continuous parameterization.

It is worth noting that the pairing contribution becomes active at $\mu_0$ for the two-switch parameterization, Eq.~\eqref{eq:Delta_soft}, and at the similar value $\tilde\mu_0$ in the non-local form of the gap, Eq.~\eqref{eq:gaussian_gap}. However, the phase transition occurs at a baryon chemical potential above this onset as shown in Fig.~\ref{fig:pressure_mu}. Therefore, the present work assumes that quark matter appears already in a paired state as shown in Figs.~\ref{fig:switching_weights} and \ref{fig:effective_gap}. The present parameterization is also not unique; it is chosen to
capture the physically motivated behavior of the pairing gap while maintaining
a simple and numerically stable solution suitable for systematic studies.

We also note that the approach to the conformal limit at high densities is not a consequence of the asymptotic branch of the pairing gap. It follows from the first term of Eq.~\eqref{eq:ABPR}, since the $\mu_B^4$ term grows faster than both the pairing term and the bag constant. At large $\mu_B$ it therefore dominates, and $c_s^2\to1/3$. This would hold even for a constant gap; in that case, however, the constant pairing contribution stiffens the equation of state, and $c_s^2$ approaches $1/3$ from above~[see Sec.~\ref{sec:constant_gap}]. The asymptotic fall-off $\Delta\to0$ instead leads to an approach from below as shown in Fig.~\ref{fig:cs2_asymptotic}, and at the same time lets the effective gap follow the high-$\mu_B$ suppression found in the non-local treatment of Blaschke et al.~\cite{Blaschke:2022egm}, as illustrated in Fig.~\ref{fig:gap_comparison}.

\section{Construction of the Hybrid Equation of State}
\label{sec:hybrid_eos}

Having established the physical motivation for a medium-dependent pairing
gap and constructed the two-switch parameterization, we now incorporate this
quark-matter description into the hybrid equation of state. The hadronic
phase and the quark phase as introduced in earlier sections are stitched together through a Maxwell construction~\cite{Glendenning2000}, corresponding to a sharp first-order phase transition.

\subsection{\textbf{Parameterization of the Hybrid EoS}}
\label{sec:parameters}

The parameter set used for the hybrid equation of state is summarized
in Tables~\ref{tab:hadronic_parameters} and \ref{tab:quark_parameters}. 
For completeness, we provide in Table~\ref{tab:Gaussian} the parameters of the fit with the non-local model, Eq.~\eqref{eq:gaussian_gap}, using a Gaussian form factor.
The parameters of the hadronic sector
are inherited from the MM\,+\,USEC parameterization and determine the
properties of nuclear matter around and above saturation density; at low densities the hadronic EoS already includes the SLy4 crust matched at $0.5\,n_0$ (Sec.~\ref{sec:crust}). 
The binding energy per nucleon at saturation $E_0^{\mathrm{sat}}$ is based on the well-accepted result \cite{Oertel:2016bki,Lattimer:2010uk}. The incompressibility $K_0$ is taken as $230$~MeV, which lies within the empirical range $K_0=240\pm20$~MeV extracted from giant monopole resonance data~\cite{Shlomo:2006ole,Garg:2018uam}, while the skewness parameter $J_0$, which is very poorly constrained, again introduces a model-dependent choice; in this case, it is chosen to be $648$~MeV for a good fit to the DD2 EoS.
The choice of the parameters $S_*=21.361$~MeV and $\alpha = 0.516$ is explained in Sec.~\ref{sec:hadronic}. The
reference density $n_*=0.105~\mathrm{fm}^{-3}$ comes from the work of Danielewicz and Lee~\cite{Danielewicz:2013upa}. Figure~\ref{DD2_Comparison} shows that, with these parameters, the MM\,+\,USEC parameterization provides a reliable description of hadronic matter in the density range in which it is used.

The numerical values adopted for the quark-sector parameters introduced
in Sec.~\ref{sec:quark} are chosen to obtain a sufficiently stiff
quark-matter equation of state while maintaining a causal stellar
sequence. In particular, the low-density pairing parameters
$\Delta_0$, $\mu_0$, $\mu_1$, and $k$ are fine-tuned to reproduce the qualitative rising behavior of the gap as observed in Fig.~\ref{fig:gap_comparison} and found in the non-local treatment of Blaschke et al.~\cite{Blaschke:2022egm}. The value $k=4.188$ sets the sharpness of the turnover; increasing $k$ by a few percent pushes the maximum of the speed of sound to the causal limit, while a considerable decrease lowers the maximum possible neutron star mass supported by the equation of state. The intermediate pairing scale is fixed by
$\Delta_C=160.19$~MeV, which is a constant inspired by the original ABPR scheme~\cite{Alford:2004pf}, while the switch parameters
$(\mu_{s1},W_1)$ and $(\mu_{s2},W_2)$ are chosen to provide a smooth transition between the low-density, intermediate, and asymptotic pairing regimes. 

The perturbative correction parameter $a_4$ controls the
high-density quark contribution as it dominates at asymptotic values of the chemical potential and is adjusted to $0.357$, while the bag constant
$B=107.94$~MeV\,fm$^{-3}$ shifts the quark pressure and is used to place the hadron--quark coexistence point in the desired chemical-potential range. Smaller values of $a_4$ would raise the maximum mass but violate causality or the Seidov criterion, whereas larger values do not reach the PSR J0740+6620 constraint (Sec.~\ref{sec:param_space}). The bag constant plays a major role in determining the onset mass
for the appearance of twin stars, which will be described in Sec.~\ref{sec:m-r plot}, and is fine-tuned to obtain mass twins at $1.4\,M_\odot$. Together, these parameters give a pairing profile that remains
sufficiently strong in the density range relevant for the hybrid-star
sequence while decreasing toward the asymptotic regime.

\bigskip

\begin{table}[H]
\centering
\begin{tabularx}{\textwidth}{CC}
\toprule
\textbf{Parameter} & \textbf{Value} \\
\midrule
$E_0^{\mathrm{sat}}$ & $-16.0$ MeV \\
$K_0$ & $230$ MeV \\
$J_0$ & $648$ MeV \\
$S_*$ & $21.361$ MeV \\
$\alpha$ & $0.516$ \\
$n_*$ & $0.105$ fm$^{-3}$ \\
\bottomrule
\end{tabularx}
\caption{Parameter set adopted for the hadronic equation of state.}
\label{tab:hadronic_parameters}
\end{table}

\vspace{-0.8cm}

\begin{table}[H]
\centering
\begin{tabularx}{\textwidth}{CC}
\toprule
\textbf{Parameter} & \textbf{Value} \\
\midrule
$a_4$ & $0.357$ \\
$\Delta_0$ & $64.13$ MeV \\
$\Delta_C$ & $160.19$ MeV \\
$\mu_0$ & $852.9$ MeV \\
$\mu_1$ & $1377.8$ MeV \\
$k$ & $4.188$ \\
$\mu_{s1}$ & $1323.5$ MeV \\
$W_1$ & $496.7$ MeV \\
$\mu_{s2}$ & $1975.6$ MeV \\
$W_2$ & $749.3$ MeV \\
$B$ & $107.94$~MeV\,fm$^{-3}$ \\
\bottomrule
\end{tabularx}
\caption{Parameter set adopted for the quark ABPR equation of state with the two-switch parameterization.}
\label{tab:quark_parameters}
\end{table}

\vspace{-0.8cm}

\begin{table}[H]
\centering
\begin{tabularx}{\textwidth}{CC}
\toprule
\textbf{Parameter} & \textbf{Value} \\
\midrule
$\tilde\Delta_0$ & $96.1$ MeV \\
$\tilde\mu_0$ & $801.3$ MeV \\
$\Lambda_0$ & $632.3$ MeV \\
\bottomrule
\end{tabularx}
\caption{Parameters of the Gaussian non-local quark model form, Eq.~\eqref{eq:gaussian_gap}, fitted to the chemical potential--dependent pairing gap of the two-switch parameterization.}
\label{tab:Gaussian}
\end{table}

\begin{figure}[ht]
    \centering
    \includegraphics[width=0.8\columnwidth]{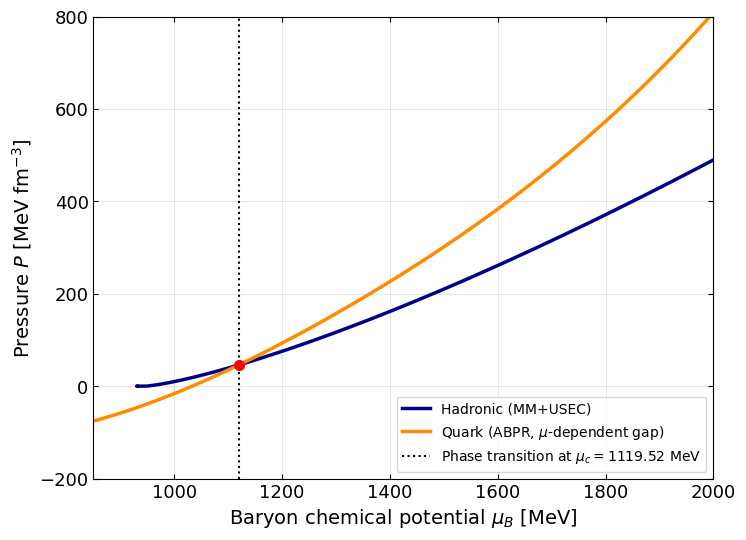}
    \caption{\small Pressure $P$ as a function of the baryon chemical potential
    $\mu_B$ for the hadronic EoS (blue) and the
    quark EoS (orange). The intersection of the two curves, marked by the red point and the dotted vertical line, determines the critical chemical potential $\mu_c$ and critical pressure $P_c$. Below $\mu_c$, the hadronic phase
is thermodynamically favored, while the quark phase becomes favored above the transition point.}
    \label{fig:pressure_mu}
\end{figure}

Figure~\ref{fig:pressure_mu} illustrates the transition in the
pressure--chemical-potential plane. For the parameter
set considered here, the crossing occurs at
$\mu_c \simeq 1119.52~\mathrm{MeV}$ and
$P_c \simeq 45.90~\mathrm{MeV\,fm^{-3}}$. Without the bag constant, the quark phase would become thermodynamically favored at lower chemical potentials; its inclusion shifts the crossing to the desired transition region by reducing the quark pressure by a constant amount. 

The blue hadronic sequence originates from the contribution of the
nucleonic rest mass, $m_N\simeq939$~MeV, to the energy density. This
contribution enters the total energy per baryon as a density-independent constant. Consequently, it does not contribute directly to the pressure. As seen
from Eq.~\eqref{eq:P_had}, the pressure is obtained from the density derivative of the energy per baryon.
Thus, while the nucleonic rest mass contributes to the energy density, its density-independent contribution cancels from the pressure. The pressure is consequently generated by the density-dependent interaction and symmetry-energy terms, becoming non-zero as the baryon density increases.

\subsection{\textbf{Maxwell Construction}}
\label{sec:maxwell}

The transition between hadronic and quark matter is determined by the Gibbs
conditions \cite{Glendenning2000} of thermal (equal temperatures, $T=0$), chemical (equal chemical potentials) and mechanical (equal pressures) equilibrium, which for compact stars reduce to the condition for intersecting pressure curves of the hadronic and quark matter phases,
\begin{equation}
P_{\rm H}(\mu_c)=P_{\rm Q}(\mu_c)=P_c.
\label{eq:maxwell_condition}
\end{equation}
Here $\mu_B=\mu_c$ defines the critical baryon chemical potential, and $P_{\rm H}$ and $P_{\rm Q}$ denote the pressures of hadronic and quark matter, Eqs.~\eqref{eq:P_had} and \eqref{eq:ABPR}. 
The equality of the hadronic and quark pressures at $\mu_c$ defines the critical pressure $P_c$ introduced earlier. At chemical potentials
below $\mu_c$, the hadronic phase has the larger pressure and is therefore
thermodynamically favored, whereas above $\mu_c$ the quark phase becomes
the preferred state. As is evident, there is no definitive signature of a discontinuity pertaining to the phase transition in Fig.~\ref{fig:pressure_mu}. However, the specific point in Fig.~\ref{fig:pressure_mu} indicated by the red circular marker and the dotted vertical line is obtained from the condition in Eq.~\eqref{eq:maxwell_condition}.

\begin{figure}[h]
    \centering
    \includegraphics[width=0.8\textwidth]{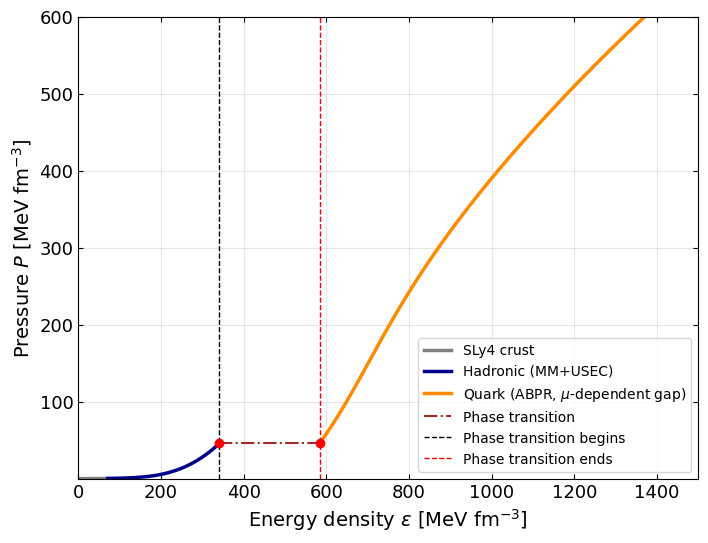}
    \caption{
    Pressure as a function of energy density for the SLy4 crust (gray), the hadronic
    EoS (blue) and the quark EoS with the medium-dependent pairing gap (orange). The
    first-order phase transition is implemented through a Maxwell
    construction, represented by the brown dash-dotted segment
    connecting the hadronic and quark endpoints (red markers) at the critical
    pressure $P_c$. The black and red dashed vertical lines mark $\varepsilon_{\rm crit}$ and $\varepsilon_{\rm onset}$, the beginning and the end of the phase transition.
    }
    \label{fig:maxwell}
\end{figure}

The Maxwell construction produces a discontinuity in the energy density
while maintaining pressure continuity across the transition. Denoting the
energy density of hadronic matter at the transition by
$\varepsilon_{\rm crit} = \varepsilon(\mu_c)$ [see Eq.~\eqref{eq:eps_had_muB}] and the energy density at the onset of quark matter by $\varepsilon_{\rm onset}=\varepsilon_{\rm Q}(\mu_c)$ [see Eq.~\eqref{eq:eps_quark}], the resulting
energy-density jump is
$\Delta\varepsilon=\varepsilon_{\rm onset}-\varepsilon_{\rm crit}$.
In this work, such a jump is obtained in the pressure--energy-density plane, as shown in Fig.~\ref{fig:maxwell}.

The hadronic and quark
branches have a finite separation at the critical pressure $P_c$ denoted by the brown dash-dotted segment, extending from $\varepsilon_{\rm crit}$ to
$\varepsilon_{\rm onset}$.

For the present parameter set, the transition occurs at
$P_c=45.90~\mathrm{MeV\,fm^{-3}}$, with the hadronic and quark
endpoints located at
$\varepsilon_{\rm crit}=341.54~\mathrm{MeV\,fm^{-3}}$ and
$\varepsilon_{\rm onset}=583.82~\mathrm{MeV\,fm^{-3}}$, respectively.
Thus, the energy-density discontinuity is
$\Delta\varepsilon
=242.28~\mathrm{MeV\,fm^{-3}}$. This discontinuity is a characteristic feature of the first-order transition and determines the strength of the transition in the stellar matter. In particular, its ratio to the critical energy density $\varepsilon_{\rm crit}$ determines the stability of the stellar structure at the onset of the transition via the Seidov criterion discussed below in Sec.~\ref{sec:seidov}.

\subsection{\textbf{Speed of Sound}}
\label{sec:cs2}

\begin{figure}[h]
    \centering
    \includegraphics[width=0.8\linewidth]{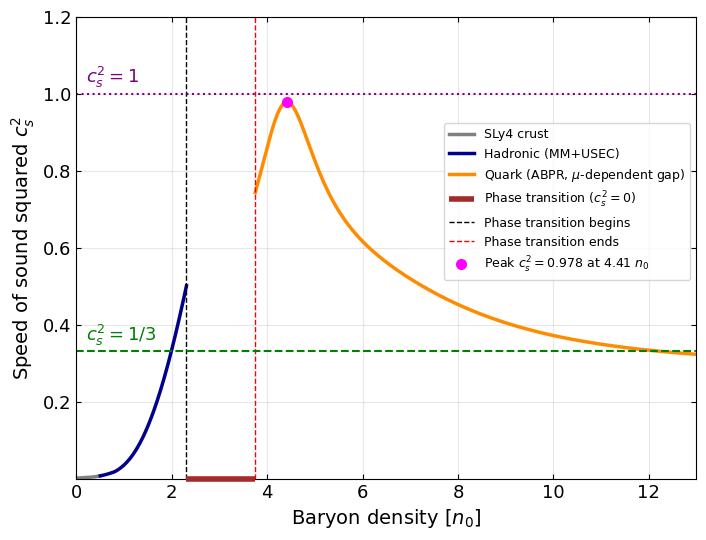}
    \caption{Squared speed of sound $c_s^2$ as a function of the
    baryon density normalized to the nuclear saturation density, for the SLy4 crust (gray), the hadronic EoS (blue) and the quark EoS (orange).
    The dashed vertical lines indicate the beginning (black) and end (red) of the
    first-order phase transition, and the brown segment marks $c_s^2=0$ in the coexistence region between them. The magenta marker indicates the maximum $c_s^2\simeq0.978$ at $n_B\simeq4.41\,n_0$, while the horizontal lines show the
    conformal and causal limits.}
    \label{fig:cs2_profile}
\end{figure}

The squared speed of sound, defined as $c_s^2=dP/d\varepsilon$, is shown in
Fig.~\ref{fig:cs2_profile}. 
Since the Maxwell construction defines a phase of coexistence with constant pressure between 
$\varepsilon_{\rm crit}$ and $\varepsilon_{\rm onset}$, the squared speed of sound vanishes in this domain.
For the adopted parameter set, the transition begins
at $n_B\simeq2.31\,n_0$ and quark matter appears at
$n_B\simeq3.75\,n_0$. In the quark phase, the rapid growth and subsequent flattening of the pairing gap around the crossover from the soft to the stiff branch
produces a pronounced maximum of $c_s^2\simeq0.978$ at $n_B\simeq4.41\,n_0$, remaining below
the causal limit $c_s^2=1$ and providing the stiffness required to
support a $2\,M_\odot$ star. At higher densities, $c_s^2$ decreases and  approaches the conformal limit $1/3$.

\begin{figure}[h!]
    \centering
    \includegraphics[width=0.8\linewidth]{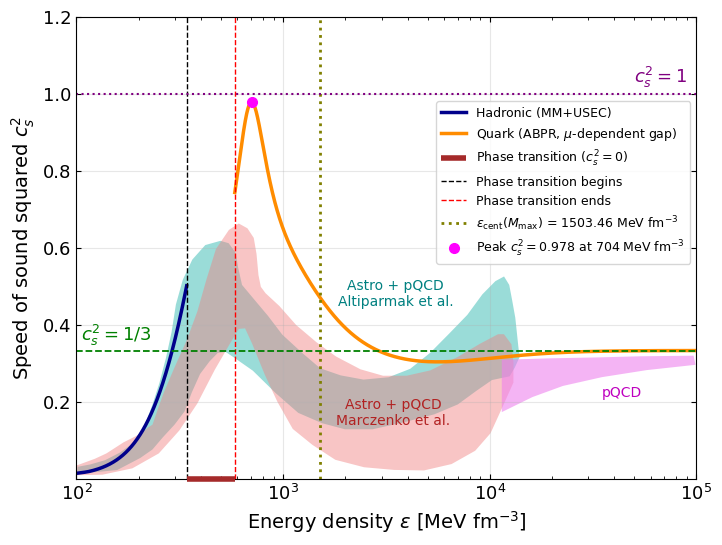}
    \caption{Squared speed of sound over an extended range of energy densities up to the domain of validity of perturbative QCD, compared to constraint regions extracted from observations of neutron stars by Altiparmak et al. \cite{Altiparmak:2022bke} and Marczenko et al. \cite{Marczenko:2022jhl} and the perturbative QCD region beyond 10 GeV\,fm$^{-3}$ defined in Fraga et al. \cite{Fraga:2013qra}.
    The result of the present work shows the qualitative features of those constraints with a strong peak at about 0.7 GeV\,fm$^{-3}$ (magenta marker) and the approach to the conformal
    limit $c_s^2=1/3$ from below at high energy density~\cite{Ivanytskyi:2024zip}.
    Vertical lines indicate the beginning (black dashed) and the end (red dashed) of the phase transition, between which the brown segment marks $c_s^2=0$, as well as the central energy density $\varepsilon_{\rm cent}(M_{\max})=1503$~MeV\,fm$^{-3}$ of the maximum-mass hybrid star configuration (olive dotted). The energy-density axis is logarithmic and starts at 100~MeV\,fm$^{-3}$; the SLy4 crust lies below this value and is therefore not shown (cf.\ the low-density part of Fig.~\ref{fig:cs2_profile}).}
    \label{fig:cs2_asymptotic}
\end{figure}

The asymptotic behavior is further illustrated in
Fig.~\ref{fig:cs2_asymptotic}, where the energy density range is extended to
$100$~GeV\,fm$^{-3}$, the domain of validity of perturbative QCD. 
The squared speed of sound approaches the conformal value
$c_s^2=1/3$ from below, consistent with the qualitative high-density
behavior obtained in perturbative QCD~\cite{Kurkela:2009gj,Annala:2019puf}.
As discussed in Sec.~\ref{sec:quark}, the approach to the conformal limit itself is driven by the $\mu_B^4$ term, while the approach from below results from the asymptotic fall-off of the pairing gap, as the onset of the asymptotic branch practically switches off the contribution of the other branches. 
In principle, the parameter $a_4$ can be modified to be density dependent in order to incorporate the asymptotic behavior in accordance with perturbative QCD \cite{Blaschke:2022egm}. 
However, in the present work we take $a_4$ to be constant.
We show in Fig.~\ref{fig:cs2_asymptotic} the constraint region from perturbative QCD beyond $10$~GeV\,fm$^{-3}$ defined in Fraga et al.~\cite{Fraga:2013qra} and the regions from Bayesian analyses of available neutron star observations by Altiparmak et al.~\cite{Altiparmak:2022bke} and Marczenko et al.~\cite{Marczenko:2022jhl}%
\footnote{We note that energy densities beyond the vertical olive dotted line in Fig.~\ref{fig:cs2_asymptotic} are not accessible in stable neutron stars.}.
The latter exhibit a peak value of $c_s^2\sim 0.6$ at $3$--$4\,n_0$ but no observational evidence for a strong first-order phase transition (as in our model) because of too 

large uncertainties in the mass and radius measurements of neutron stars that do not allow for a conclusive observation of such a transition.
A peak of $c_s^2\sim 0.9$ in the crossover window $2$--$4\,n_0$ is also obtained in the three-window description of the hadron-to-quark matter transition by Masuda et al. \cite{Masuda:2012ed}.
It is also a characteristic feature of the quarkyonic model for the crossover transition starting at $1.6\,n_0$ with a peak of $c_s^2\sim 0.94$ at $4.2\,n_0$, as obtained by McLerran and Reddy in Ref.~\cite{McLerran:2018hbz}.
Our model shares this qualitative feature with these approaches, but as an additional feature exhibits a strong first-order phase transition signaled by the vanishing of the speed of sound. 

\section{Results}

The hadronic and quark equations of state constructed in the previous
sections are combined through the Maxwell prescription to obtain the
hybrid equation of state. The resulting $P(\varepsilon)$ relation is then
used as input to a numerical Tolman--Oppenheimer--Volkoff~\cite{Tolman:1939jz,Oppenheimer:1939ne} solver to determine the corresponding
compact-star sequences. The main results are presented below, beginning
with the properties of the phase transition and its stability
implications.

\subsection{\textbf{Seidov Criterion}}
\label{sec:seidov}
The stability of the stellar sequence at the onset of the first-order
transition can be assessed using the Seidov criterion
\cite{Alford:2013aca,Seidov1971}. For a transition at the critical pressure $P_c$, with the critical energy density
$\varepsilon_{\rm crit}$ and the discontinuity $\Delta\varepsilon=\varepsilon_{\rm onset}-\varepsilon_{\rm crit}$ (Sec.~\ref{sec:maxwell}), the onset of a
quark-matter core destabilizes the connected sequence when

\begin{equation}
\frac{\Delta\varepsilon}{\varepsilon_{\rm crit}}
>
\frac{1}{2}+\frac{3}{2}\frac{P_c}{\varepsilon_{\rm crit}}.
\label{eq:seidov}
\end{equation}

\begin{figure}[h]
    \centering
    \includegraphics[width=0.8\linewidth]{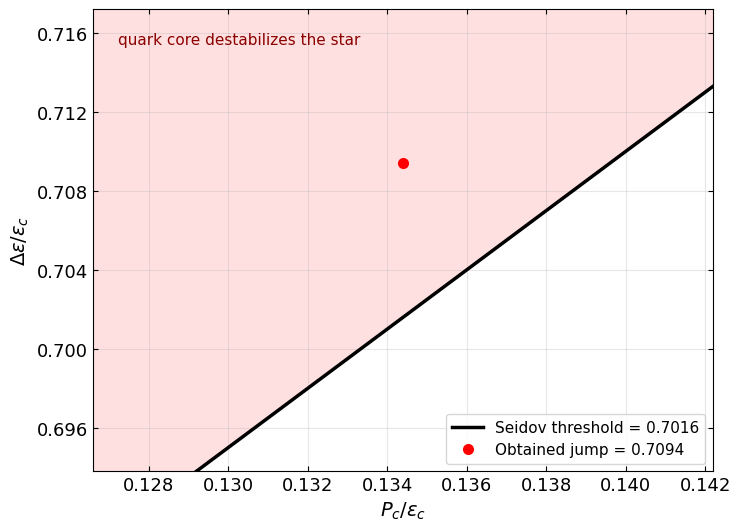}
    \caption{Location of the present hybrid equation of state in the
    Seidov parameter space. The red point corresponds to the obtained
    energy-density discontinuity, while the black line denotes the
    Seidov stability threshold.}
    \label{fig:seidov}
\end{figure}

For the present EoS,
$\Delta\varepsilon/\varepsilon_{\rm crit}=0.7094$, which is slightly above the critical value $0.7016$, the right-hand side of Eq.~\eqref{eq:seidov}.  
As shown in Fig.~\ref{fig:seidov}, the transition therefore
lies in the regime where the onset of quark matter destabilizes the
connected stellar sequence. The subsequent restoration of stability is determined by the full stellar sequence obtained from the TOV
equations.

According to the
classification of Alford et al.~\cite{Alford:2013aca}, the transition can therefore lead either to an absent hybrid branch or to a disconnected third-family branch. The distinction is determined
by the subsequent restoration of stability in the stellar sequence.
For the disconnected branch, stability is restored at higher central
energy density, corresponding to $dM/d\varepsilon_{\rm cent}>0$, whereas
for an absent branch the instability persists and no second stable
branch emerges. Here, $\varepsilon_{\rm cent}$ denotes the central energy density. This behavior is examined directly from the
mass--radius relation in the following section. It is the second stable branch that reaches $2\,M_\odot$.

\subsection{\textbf{Mass--Radius Relation}}
\label{sec:m-r plot}
\begin{figure}[t]
    \centering
    \includegraphics[width=0.8\linewidth]{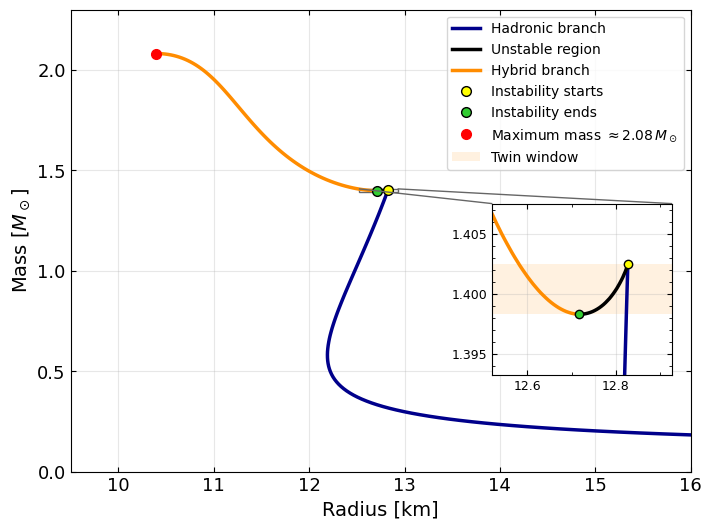}
    \caption{Mass--radius relation for the hybrid equation of state.
    The blue and orange curves represent the stable hadronic and hybrid
    branches, respectively, while the black segment denotes the
    unstable region following the onset of the first-order phase
    transition. The yellow and green markers indicate the beginning and
    end of the instability, respectively. The red marker denotes the
    maximum-mass configuration on the hybrid branch. The inset
    magnifies the narrow region around the transition, showing the
    termination of the stable hadronic branch and the subsequent
    restoration of stability on the disconnected hybrid branch; the shaded band marks the twin window $1.3983\leq M/M_\odot\leq1.4025$. The sequence includes the SLy4 crust.}
    \label{fig:mass_radius}
\end{figure}

In Fig.~\ref{fig:mass_radius} we show the mass--radius ($M$--$R$) relation resulting from the solution of the TOV equations with our EoS, including the SLy4 crust (Sec.~\ref{sec:crust}). 
The stable hadronic sequence, represented
by the blue curve, terminates at the onset of the first-order phase
transition at a mass of $1.4025\,M_\odot$ and a radius of $12.83$~km. Beyond this
point, the appearance of a quark-matter core initially destabilizes the
stellar configuration. The short black segment in the figure
corresponds to this unstable region, characterized by
$dM/d\varepsilon_{\rm cent}<0$, in agreement with the Seidov analysis.

At higher central energy density, stability is restored at $1.3983\,M_\odot$ and $12.72$~km, as indicated
by the green point. The subsequent stable configurations form a new
hybrid branch, shown in orange. Since this stable branch is separated
from the hadronic sequence by a finite unstable interval, its
restoration of stability directly establishes the presence of a
disconnected third-family branch \cite{Alford:2013aca}. The inset in
Fig.~\ref{fig:mass_radius} highlights this narrow transition region,
showing explicitly the termination of the stable hadronic sequence,
the intermediate unstable segment, and the subsequent reappearance of
stable hybrid configurations.

The second stable branch (orange) begins at a mass of
approximately $1.4\,M_\odot$.
Consequently, it closely overlaps in mass with the stable hadronic branch (blue),
allowing two distinct stable configurations with approximately the same mass but different radii. This realizes a
twin-star configuration near $1.4\,M_\odot$. The twin window, i.e.\ the mass range in which both branches are stable, extends from $1.3983$ to $1.4025\,M_\odot$, giving $\Delta M_{\rm twin}\simeq0.004\,M_\odot$. Within this window the radius difference between the hadronic and the hybrid twin grows from $\Delta R\simeq0.11$~km at the lower edge to $0.25$~km at the upper edge; at exactly $1.4\,M_\odot$ the hadronic star has $R=12.83$~km and its hybrid twin $R=12.63$~km, i.e.\ $\Delta R\simeq0.19$~km. The hybrid branch then continues to higher masses and reaches a maximum mass of $2.081\,M_\odot$ at $R=10.39$~km, with a central energy density of $1503$~MeV\,fm$^{-3}$, while a $2\,M_\odot$ star has $R=10.89$~km. This demonstrates
that the same equation of state supports both lower-mass twin
configurations and massive hybrid stars.

\begin{figure}[!t]
    \centering
    \includegraphics[width=0.94\linewidth]{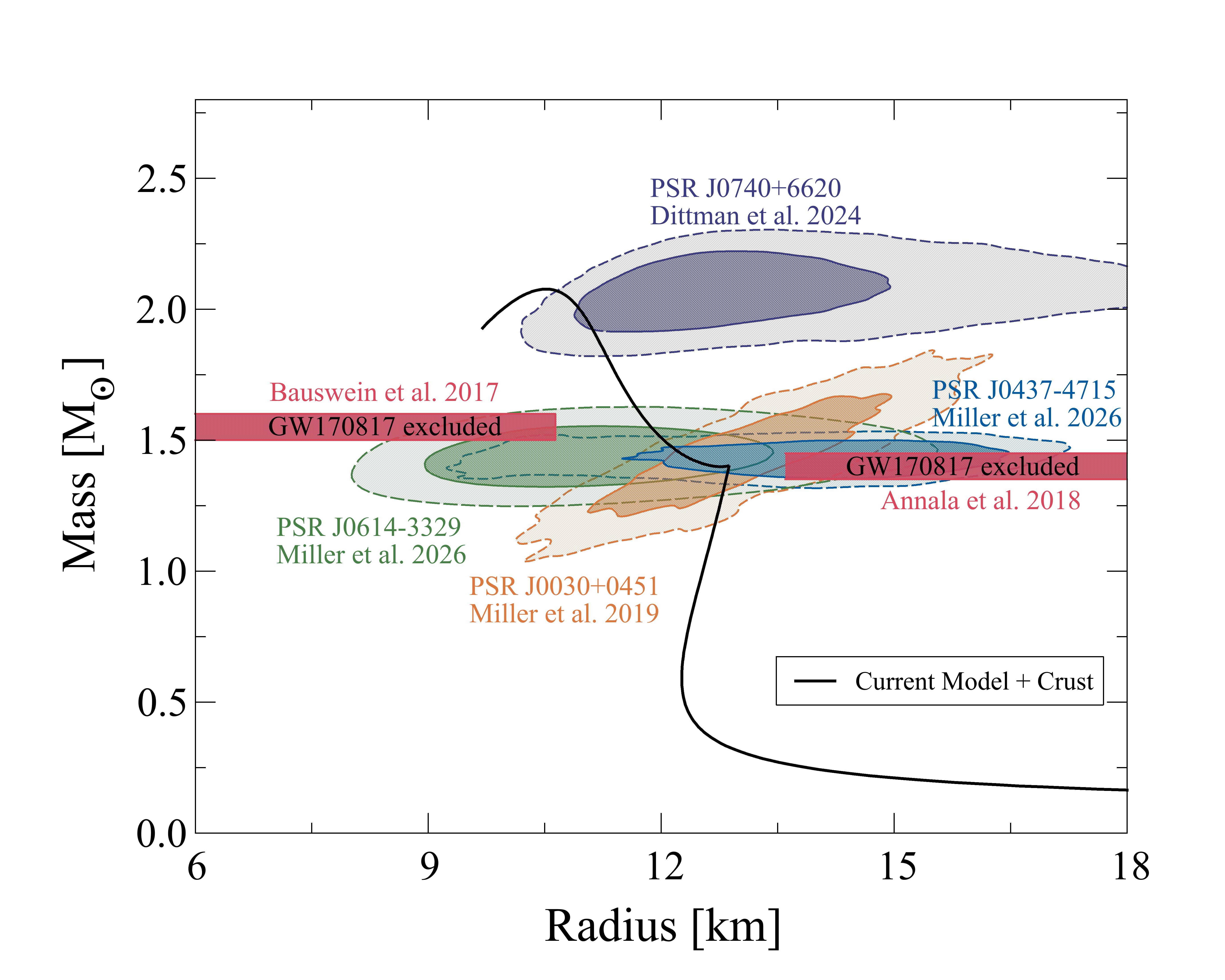}
    \caption{Mass--radius relation of Fig.~\ref{fig:mass_radius} (black solid line), compared with observational constraints. The constraints shown
    include mass--radius posteriors from massive pulsars, NICER
    measurements, %HESS J1731$-$347, 
    and GW170817 \cite{Bauswein:2017vtn,Miller:2019cac,Miller:2026vpr,Dittmann:2024mbo,Miller:2025qfq,PhysRevLett.120.172703}. As is evident, the resulting sequence falls into the 1$\sigma$ confidence regions of the NICER measurements of PSR J0030+0451, PSR J0437$-$4715, and PSR J0614$-$3329~(Refs.~\cite{Miller:2025qfq,Miller:2019cac,Miller:2026vpr}), which have been discussed as potential twin-star candidates~\cite{Li:2024sft,Ayriyan:2026goq}, and enters the 1$\sigma$ region of PSR J0740+6620~\cite{Dittmann:2024mbo}.}
    \label{fig:mass_radius_obs}
\end{figure}

To assess the compatibility of the resulting stellar sequence with
current astrophysical constraints, the mass--radius relation is shown in Fig.~\ref{fig:mass_radius_obs},
together with observational constraints from massive pulsars,
NICER mass--radius measurements, and the gravitational-wave event GW170817
\cite{Miller:2025qfq,Miller:2019cac,Miller:2026vpr,Dittmann:2024mbo,Bauswein:2017vtn,PhysRevLett.120.172703}. This provides an overall assessment of the location of the
predicted stellar sequence in the observationally allowed
mass--radius plane. The inner and outer contours shown for the
individual measurements correspond to their $1\sigma$ and $2\sigma$
credible regions, respectively. The resulting sequence is therefore compatible
with the range of observational constraints while retaining the
disconnected hybrid branch and the twin-star configurations around
$1.4\,M_\odot$.

% =====================================================================================================
% Section 6: Parameter-Space Analysis  (after Section 5; the Discussion becomes Section 7)
% Figures: Figures_new/figPS1 ... figPS8
% =====================================================================================================

\section{Parameter-Space Analysis}
\label{sec:param_space}

The parameter set of Table~\ref{tab:quark_parameters} was tuned to produce mass twins at $1.4\,M_\odot$ (Sec.~\ref{sec:parameters}). In this section, we examine how much freedom the model leaves around this set: which constraints limit the quark-matter parameters, how sensitive the stellar sequence is to each of them, and how large the region of acceptable parameter sets is. The hadronic EoS is kept fixed throughout, and only the quark-matter parameters are varied.

\subsection{\textbf{Constraints}}
\label{sec:ps_constraints}

A parameter set is accepted if the resulting hybrid EoS fulfills the following conditions:
\begin{itemize}[leftmargin=11mm,labelwidth=11mm,labelsep=2mm,align=left]
\item[(C1)] \textit{Twins at $1.4\,M_\odot$.} The twin window of Sec.~\ref{sec:m-r plot}, bounded by the onset mass $M_{\rm onset}$ at which the quark core appears and the mass $M_{\rm min}$ at which stability is restored, has to contain $1.4\,M_\odot$, i.e., $M_{\rm min}\le1.4\,M_\odot\le M_{\rm onset}$.
\item[(C2)] \textit{Seidov criterion.} Equation~\eqref{eq:seidov} has to be fulfilled, so that the hybrid branch is disconnected from the hadronic one. We quantify the distance from the threshold by the Seidov margin
\begin{equation}
\delta_{\rm S}\equiv\frac{\Delta\varepsilon}{\varepsilon_{\rm crit}}-\left(\frac{1}{2}+\frac{3}{2}\frac{P_c}{\varepsilon_{\rm crit}}\right)
\label{eq:seidov_margin}
\end{equation}
and require $\delta_{\rm S}>0$. For the chosen set, $\delta_{\rm S}=0.0078$ (Sec.~\ref{sec:seidov}).
\item[(C3)] \textit{Causality.} $c_s^2\le1$ in the entire quark phase.
\item[(C4)] \textit{Maximum mass.} $M_{\max}\ge2\,M_\odot$.
\item[(C5)] \textit{PSR J0740+6620.} The hybrid branch has to enter the $1\sigma$ region of PSR J0740+6620~\cite{Dittmann:2024mbo}. Since the hybrid branches considered here approach this region from the small-radius side, we define the penetration depth
\begin{equation}
\delta R_{\rm J0740}\equiv\max_{M}\left[R(M)-R_{\rm edge}(M)\right],
\label{eq:penetration}
\end{equation}
where $R_{\rm edge}(M)$ is the small-radius boundary of the $1\sigma$ contour and the maximum is taken over the mass range of the contour, $1.91\lesssim M/M_\odot\lesssim2.23$. The hybrid branch enters the region if $\delta R_{\rm J0740}>0$. For the chosen set, $\delta R_{\rm J0740}=0.06$~km, and its hybrid branch lies inside the contour between about $1.92$ and $2.00\,M_\odot$.
\item[(C6)] \textit{GW170817.} $R_{1.4}\le13.6$~km~\cite{PhysRevLett.120.172703} and $R_{1.6}\ge10.68$~km~\cite{Bauswein:2017vtn}. The first bound concerns the hadronic branch, which is the same for all sets. The second bound is implied by (C5): since the radius decreases along the hybrid branch, any branch that reaches the J0740 region, where $R\gtrsim10.9$~km, has $R_{1.6}>10.9$~km. Condition (C6) is therefore never the limiting one and is not shown separately below.
\end{itemize}
When a set violates several conditions, it is assigned in the figures below to the first violated condition in the order (C3), (C2), (C4), (C5). The same color code is used in all figures: red for acausal sets, gray for sets that do not fulfill the Seidov criterion, brown for $M_{\max}<2\,M_\odot$, pink for sets whose hybrid branch misses the J0740 region, and green for sets that fulfill all conditions.

\paragraph{\textbf{Fixing the twin mass:}}
Unless stated otherwise, we readjust $B$ for every parameter set such that the quark core appears at the same mass as for the chosen set. Since the hadronic EoS is fixed, this also fixes the transition point $(\mu_c, P_c, \varepsilon_{\rm crit})$ of Sec.~\ref{sec:maxwell}, and with it the Seidov threshold. Condition (C2) then becomes a condition on the energy density of quark matter at the transition alone,
\begin{equation}
\varepsilon_{\rm onset}>\frac{3}{2}\left(\varepsilon_{\rm crit}+P_c\right)=581.2~\mathrm{MeV\,fm^{-3}}.
\label{eq:seidov_eQ}
\end{equation}
With $\varepsilon_{\rm onset}=\mu_c n_B(\mu_c)-P_c$, Eq.~\eqref{eq:eps_quark}, this is a lower bound on the baryon density of quark matter at the transition, $n_B(\mu_c)>0.560~\mathrm{fm^{-3}}\simeq3.73\,n_0$, with $n_B$ given by Eq.~\eqref{eq:nqfull}, and the Seidov margin becomes
\begin{equation}
\delta_{\rm S}=\frac{\mu_c}{\varepsilon_{\rm crit}}\left[n_B(\mu_c)-0.560~\mathrm{fm^{-3}}\right].
\label{eq:seidov_nB}
\end{equation}
The chosen set exceeds this bound by less than $0.5\%$. Since $n_B(\mu_c)$ does not depend on $B$, the Seidov criterion at fixed onset mass is controlled by $a_4$ and by the value and slope of the pairing gap at $\mu_c$.

\paragraph{\textbf{Numerical procedure:}}
Every parameter set is treated in the same way as the chosen one: the Maxwell construction, the EoS table with the SLy4 crust, and the solution of the TOV equations with the same solver and settings as in Sec.~\ref{sec:m-r plot}. Stars with central pressures below $P_c$ contain no quark matter, so the hadronic branch is the same for all sets and is computed only once. For each set, about 70 hybrid stars are computed between the onset and beyond the maximum mass, and $M_{\rm min}$ and $M_{\max}$ are obtained by parabolic interpolation between neighboring stars. The bag constant that places the onset at a prescribed central pressure $P_t$ follows directly from $B=P_{\rm Q}(\mu_t)|_{B=0}-P_t$, where $\mu_t$ is the chemical potential of hadronic matter at the pressure $P_t$. For the chosen set, this procedure reproduces $M_{\rm onset}$, $M_{\rm min}$, $M_{\max}$, and $R(2\,M_\odot)$ of Sec.~\ref{sec:m-r plot} to within $10^{-5}\,M_\odot$ and $1$~m, respectively.

\subsection{\textbf{The $(a_4,B)$ Plane}}
\label{sec:ps_a4B}

\begin{figure}[!t]
    \centering
    \includegraphics[width=0.85\linewidth]{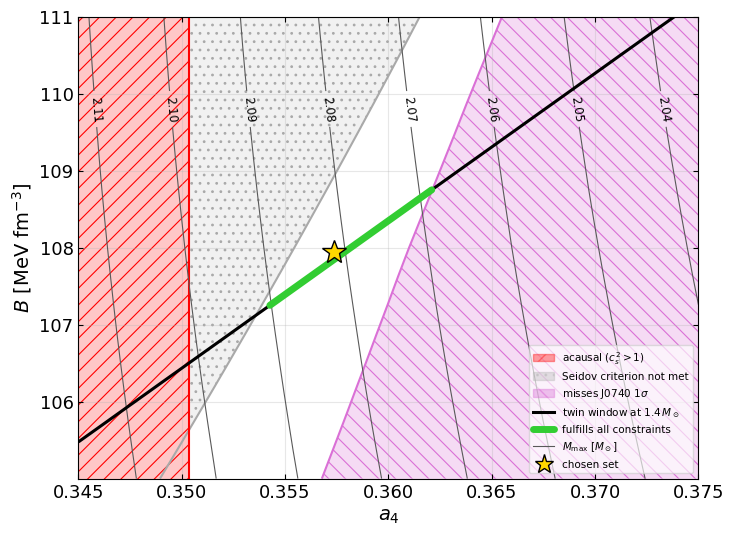}
    \caption{Constraints in the plane of the coefficient $a_4$ and the bag constant $B$; all other quark parameters as in Table~\ref{tab:quark_parameters}. Shaded regions are excluded: $c_s^2>1$ (red), Seidov criterion not fulfilled, $\delta_{\rm S}\le0$ (gray), and hybrid branch outside the $1\sigma$ region of PSR J0740+6620 (pink). Thin lines are contours of $M_{\max}$ in units of $M_\odot$. Along the black line, the quark core appears at $1.4\,M_\odot$; its green part fulfills all constraints. The star marks the chosen parameter set.}
    \label{fig:ps_map}
\end{figure}

Figure~\ref{fig:ps_map} shows which constraints are violated in the $(a_4,B)$ plane when all other quark parameters are kept at their chosen values. Along the black line, the quark core appears at $1.4\,M_\odot$. On this line, $B$ increases with $a_4$ by about $1.9~\mathrm{MeV\,fm^{-3}}$ per $0.01$ in $a_4$, since a larger $a_4$ raises the quark pressure and would otherwise move the transition to lower densities.

The causality boundary is a vertical line at $a_4\simeq0.350$. This is because $B$ shifts the quark pressure and energy density by constants of opposite sign and leaves $c_s^2$ of quark matter, as a function of $\mu_B$, unchanged; its maximum lies inside the quark phase. Along the twin line, the Seidov criterion is fulfilled for $a_4\ge0.3536$, while the hybrid branch reaches the J0740 region only for $a_4\le0.3621$. All constraints are therefore fulfilled on the segment $0.3536\le a_4\le0.3621$ with $107.1\le B\le108.8~\mathrm{MeV\,fm^{-3}}$, i.e., $a_4$ can be changed by $-1.1\%$ to $+1.3\%$ around the chosen value. The maximum mass is not a limiting factor in this plane: it ranges from $2.03$ to $2.12\,M_\odot$ over the whole map and from $2.07$ to $2.09\,M_\odot$ on the allowed segment. Its contours run almost parallel to the $B$ axis, i.e., $M_{\max}$ is set mainly by $a_4$.

\begin{figure}[!t]
    \centering
    \includegraphics[width=0.8\linewidth]{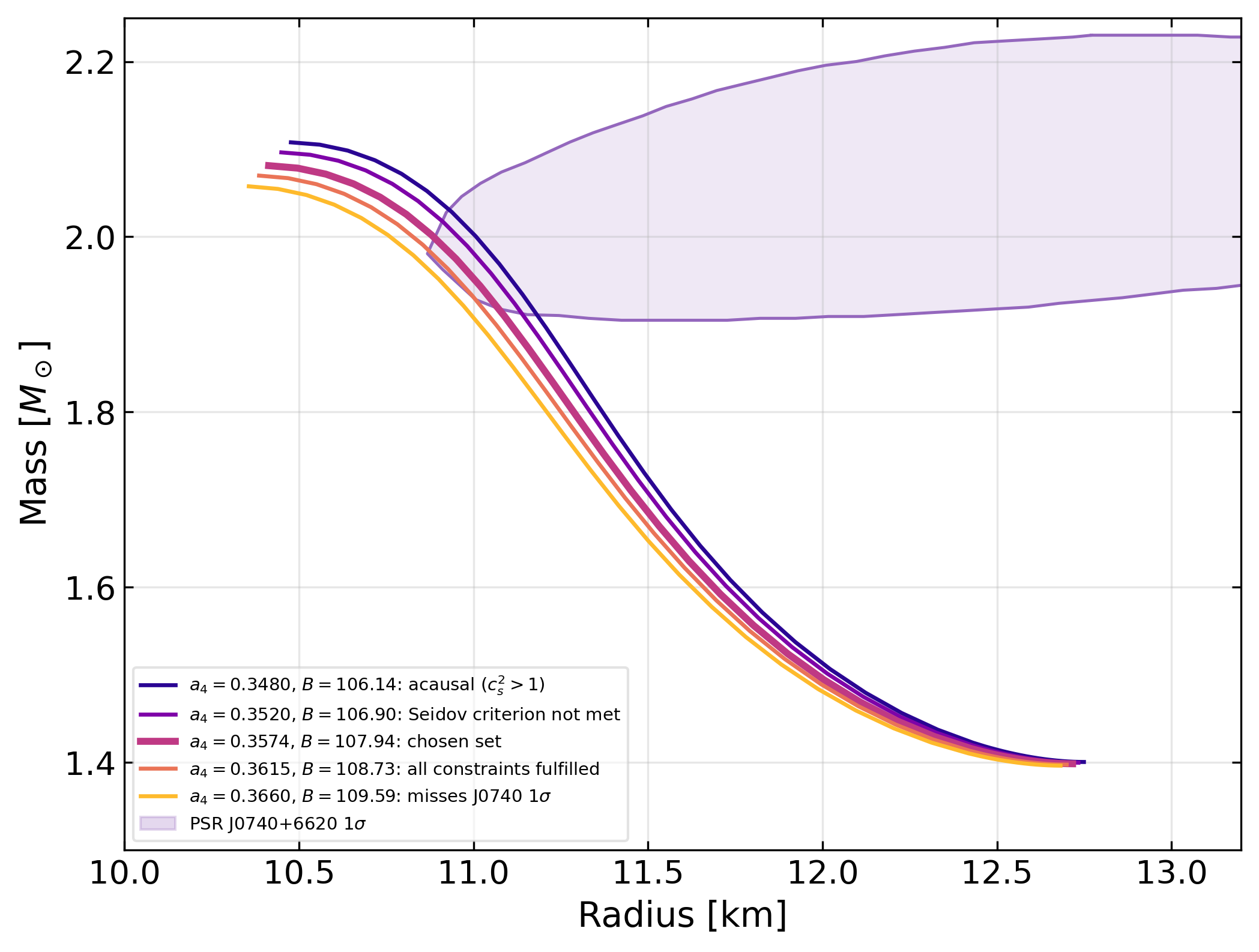}
    \caption{Hybrid branches for five parameter sets along the twin line of Fig.~\ref{fig:ps_map}, with $a_4$ as indicated and $B$ readjusted so that the quark core appears at the same mass as for the chosen set (thick curve). The legend gives the first constraint that each set violates. The shaded area is the $1\sigma$ region of PSR J0740+6620~\cite{Dittmann:2024mbo}.}
    \label{fig:ps_mr_line}
\end{figure}

Figure~\ref{fig:ps_mr_line} shows the hybrid branches of five parameter sets along the twin line, with $B$ readjusted such that the onset mass is the same as for the chosen set. All branches therefore start at the same point. As $a_4$ increases from $0.348$ to $0.366$, the branch moves to smaller radii: $M_{\max}$ decreases from $2.108$ to $2.058\,M_\odot$, $R(2\,M_\odot)$ from $11.01$ to $10.76$~km, and $\delta R_{\rm J0740}$ from $+0.17$ to $-0.045$~km. The sets that reach deepest into the J0740 region either violate causality ($a_4=0.348$, $c_s^2=1.008$) or do not fulfill the Seidov criterion ($a_4=0.352$, $\delta_{\rm S}=-0.004$), while the set with the largest $a_4$ misses the J0740 region.

\subsection{\textbf{Sensitivity to the Individual Parameters}}
\label{sec:ps_sensitivity}

\begin{figure}[htbp]
    \centering
    \includegraphics[width=0.85\linewidth]{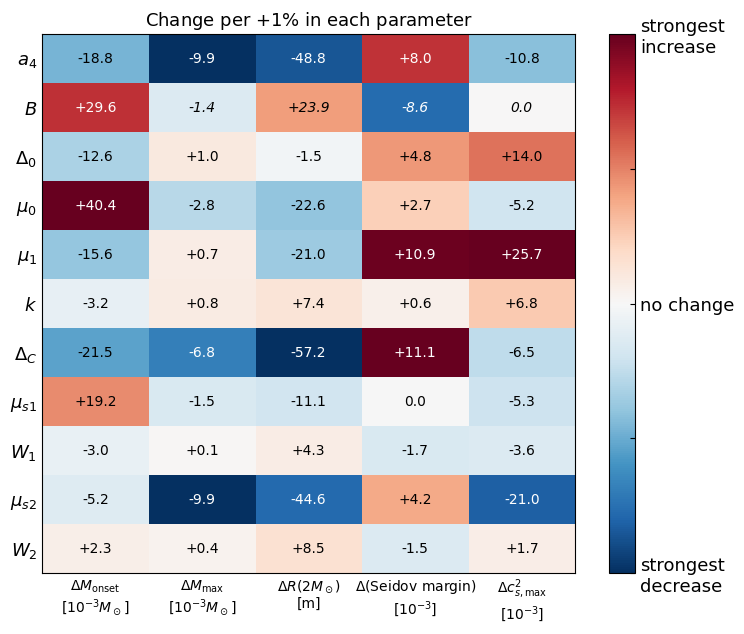}
    \caption{Change of the stellar sequence when each quark parameter is increased by $1\%$ (central differences). First column: shift of the onset mass $M_{\rm onset}$ without readjusting $B$. Other columns: changes of $M_{\max}$, $R(2\,M_\odot)$, the Seidov margin $\delta_{\rm S}$, Eq.~\eqref{eq:seidov_margin}, and the maximum of $c_s^2$, with $B$ readjusted to keep $M_{\rm onset}$ fixed. For $B$ itself (italic numbers), the onset mass is not kept fixed, since $B$ is the parameter that fixes it. The numbers give the change in the units below each column. The color shows the sign of the change (red: increase, blue: decrease) and its size relative to the largest entry in the same column.}
    \label{fig:ps_sensitivity}
\end{figure}

Figure~\ref{fig:ps_sensitivity} shows how the stellar sequence responds when each quark parameter is increased by $1\%$, obtained from central differences ($\pm1\%$). The first column gives the shift of the onset mass without readjusting $B$. In the other columns, $B$ is readjusted to keep the onset mass fixed, so that they show the changes of $M_{\max}$, $R(2\,M_\odot)$, the Seidov margin, and the maximum of $c_s^2$ at a fixed twin mass. This is not possible when $B$ itself is varied; for $B$, all columns therefore give the changes with the onset mass free to move (italic numbers).

An increase of $B$ by $1\%$ ($1.08~\mathrm{MeV\,fm^{-3}}$) raises the onset mass by $0.030\,M_\odot$, about seven times $\Delta M_{\rm twin}$. To keep $1.4\,M_\odot$ inside the twin window, $B$ has to be fixed to within about $0.1~\mathrm{MeV\,fm^{-3}}$ for given values of the other parameters, while the effect of any other parameter on the onset mass can be compensated by readjusting $B$. Besides moving the onset, the same increase lowers the Seidov margin by $8.6\times10^{-3}$, more than the margin of the chosen set, because the transition moves to a higher pressure $P_c$, which raises the Seidov threshold. The maximum of $c_s^2$ does not depend on $B$ (Sec.~\ref{sec:ps_a4B}).

By Eq.~\eqref{eq:seidov_nB}, the entries of the Seidov column are the relative changes of $n_B(\mu_c)$ multiplied by $\mu_c n_B(\mu_c)/\varepsilon_{\rm crit}\simeq1.84$. The largest effects come from $\Delta_C$, $\mu_1$, and $a_4$ ($+11.1$, $+10.9$, and $+8.0\times10^{-3}$, respectively), which increase the quark-matter density at $\mu_c$. Since $\delta_{\rm S}=7.8\times10^{-3}$, decreasing any of these three parameters by $1\%$ brings the margin to zero or below. The maximum of $c_s^2$ reacts most strongly to $\mu_1$ ($+25.7\times10^{-3}$), $\mu_{s2}$ ($-21.0\times10^{-3}$), and $\Delta_0$ ($+14.0\times10^{-3}$); an increase of $\mu_1$ by $1\%$ already violates causality. The radius $R(2\,M_\odot)$ changes by up to $57$~m per $1\%$ ($\Delta_C$), comparable to the penetration depth of the chosen set. The maximum mass changes by at most $0.01\,M_\odot$ per $1\%$, so condition (C4) is not limiting near the chosen set.

The Seidov and radius columns reveal the central tension in the parameter space. For eight of the ten parameters, the changes of $\delta_{\rm S}$ and $R(2\,M_\odot)$ have opposite signs; the exceptions are $k$ (same sign) and $\mu_{s1}$ (no change of $\delta_{\rm S}$). A larger energy-density jump, which is needed for the Seidov criterion, makes the hybrid stars more compact and moves them away from the J0740 region.

\subsection{\textbf{Gaussian Cut-off of the Pairing Gap}}
\label{sec:ps_lambda}

To test how strongly the constraints restrict the high-$\mu_B$ suppression of the gap, we rescale the gap of the chosen set with the Gaussian form factor of Eq.~\eqref{eq:gaussian_gap},
\begin{equation}
\Delta_{\Lambda_0}(\mu_B)=\Delta(\mu_B)\,\frac{\exp\left[-\mu_B^2/(3\Lambda_0)^2\right]}{\exp\left[-\mu_B^2/(3\Lambda_0^{\rm fit})^2\right]},
\label{eq:gap_Lambda}
\end{equation}
where $\Lambda_0^{\rm fit}=632.3$~MeV is the fitted value of Table~\ref{tab:Gaussian}, so that $\Lambda_0=\Lambda_0^{\rm fit}$ reproduces the chosen gap. A larger $\Lambda_0$ strengthens pairing, increasingly so at high density: for $\Lambda_0=580$--$700$~MeV, the gap at $\mu_c$ ranges from $117$ to $133$~MeV, its maximum from $126$ to $155$~MeV, and its value at $\mu_B=2.7$~GeV from $39$ to $83$~MeV.

\begin{figure}[htbp]
    \centering
    \includegraphics[width=0.75\linewidth]{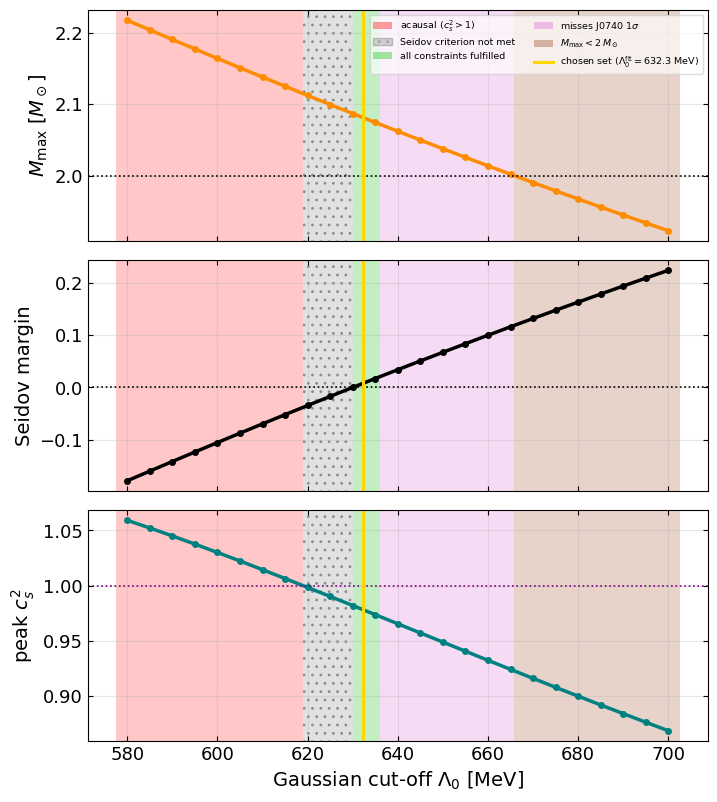}
    \caption{Dependence on the Gaussian cut-off $\Lambda_0$, with $B$ readjusted at each $\Lambda_0$ so that the onset mass stays fixed. Top: maximum mass; middle: Seidov margin $\delta_{\rm S}$, Eq.~\eqref{eq:seidov_margin}; bottom: maximum of $c_s^2$ in the quark phase. The background color indicates the first violated constraint, with the same color code as in Fig.~\ref{fig:ps_map} and brown for $M_{\max}<2\,M_\odot$; the band boundaries are obtained by linear interpolation between the grid points. The yellow line marks the chosen set ($\Lambda_0^{\rm fit}=632.3$~MeV).}
    \label{fig:ps_lambda_scan}
\end{figure}

For each $\Lambda_0$ between $580$ and $700$~MeV, in steps of $5$~MeV, we readjust $B$ to keep the onset mass fixed. The required $B$ increases from $97.4$ to $119.6~\mathrm{MeV\,fm^{-3}}$ across the scan; at fixed $B$, the onset would move from $1.74$ to $1.13\,M_\odot$. The resulting maximum mass, Seidov margin, and maximum of $c_s^2$ are shown in Fig.~\ref{fig:ps_lambda_scan}. With increasing $\Lambda_0$, $M_{\max}$ decreases from $2.22$ to $1.92\,M_\odot$, $\delta_{\rm S}$ increases from $-0.18$ to $+0.22$, and the maximum of $c_s^2$ decreases from $1.06$ to $0.87$. A larger $\Lambda_0$ increases both the gap and its slope at $\mu_c$ and thus $n_B(\mu_c)$, which increases the Seidov margin but reduces the maximum mass and the radii. Interpolating between the grid points, $c_s^2$ reaches unity at $\Lambda_0=619$~MeV, the Seidov criterion is fulfilled from $\Lambda_0=630$~MeV on, the J0740 region is missed above $\Lambda_0=636$~MeV, and $M_{\max}$ falls below $2\,M_\odot$ above $\Lambda_0=666$~MeV. All constraints are therefore fulfilled only for $630\lesssim\Lambda_0\lesssim636$~MeV, a window of about $1\%$ that contains $\Lambda_0^{\rm fit}$. Within the non-local picture, mass twins at $1.4\,M_\odot$ that are compatible with PSR J0740+6620 thus fix the cut-off $\Lambda_0$, for the given remaining gap parameters, to within a few MeV.

\subsection{\textbf{Random Variations Around the Chosen Set}}
\label{sec:ps_random}

\begin{figure}[htbp]
    \centering
    \includegraphics[width=0.8\linewidth]{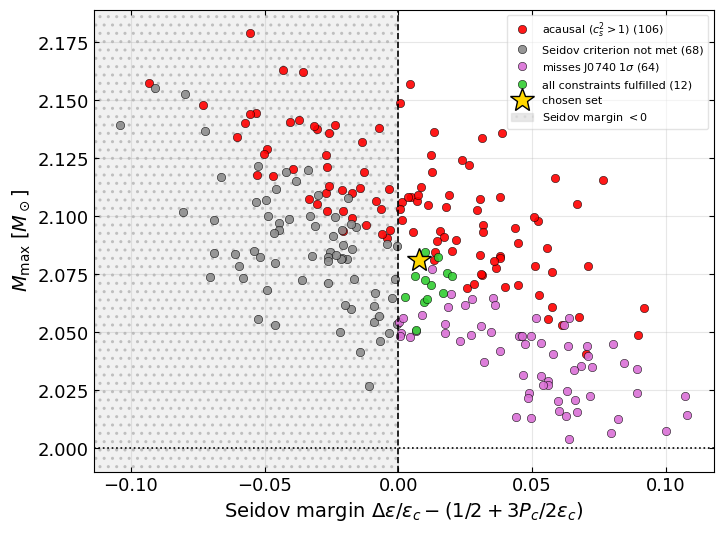}
    \caption{Maximum mass versus Seidov margin for 250 random parameter sets, in which each quark parameter except $B$ is varied independently within $\pm4\%$ of its chosen value and $B$ is readjusted to keep the onset mass fixed. The colors indicate the first violated constraint; the numbers of sets are given in the legend. The shaded half-plane corresponds to $\delta_{\rm S}<0$. The star marks the chosen set; the horizontal dotted line indicates $2\,M_\odot$.}
    \label{fig:ps_random}
\end{figure}

To test simultaneous variations of all parameters, we generate 250 random sets in which each quark parameter except $B$ is drawn independently and uniformly within $\pm4\%$ of its chosen value, with $B$ readjusted to keep the onset mass fixed. Figure~\ref{fig:ps_random} shows the maximum mass of these sets against their Seidov margin, which here measures $n_B(\mu_c)$ directly, Eq.~\eqref{eq:seidov_nB}.

Only 12 of the 250 sets ($5\%$) fulfill all constraints. 106 sets violate causality (63 of them with $\delta_{\rm S}>0$), 68 do not fulfill the Seidov criterion, and 64 miss the J0740 region, while none falls below $2\,M_\odot$ ($M_{\max}\ge2.004\,M_\odot$). The maximum mass and the Seidov margin are anticorrelated (correlation coefficient $-0.65$): a larger jump lowers $M_{\max}$. Among the causal sets with $\delta_{\rm S}>0$, those that miss the J0740 region have larger margins and lower maximum masses (medians $\delta_{\rm S}=0.051$ and $M_{\max}=2.04\,M_\odot$) than those that fulfill all constraints (medians $0.010$ and $2.07\,M_\odot$). The successful sets lie in a narrow strip just above the Seidov threshold, $0.003\le\delta_{\rm S}\le0.020$, with $2.05\le M_{\max}/M_\odot\le2.08$.

\subsection{\textbf{Ensemble of Admissible Parameter Sets}}
\label{sec:ps_ensemble}

To explore the parameter space beyond the immediate neighborhood of the chosen set, we perform four independent random walks of 500 steps each through the ranges listed in Table~\ref{tab:ps_ensemble}. Starting from the chosen set, each step changes all ten parameters other than $B$ by Gaussian increments, together with the target onset mass $u\in[1.4000,1.4060]\,M_\odot$, and $B$ is fixed by $M_{\rm onset}=u$. A step is accepted only if the new set is admissible, i.e., if it fulfills (C1)--(C4) and (C6), its squared speed of sound approaches the conformal limit from below (Sec.~\ref{sec:cs2}), and its gap remains close to the shape of the non-local model: a fit with Eq.~\eqref{eq:gaussian_gap} has to reproduce it to within $1$~MeV (root mean square; $0.58$~MeV for the chosen set). Condition (C5) is deliberately not imposed, in order to test how many admissible sets reach the J0740 region. The step size is adapted to keep the acceptance rate at about $25\%$. Out of the 2000 steps, this yields 450 admissible sets. The walks explore the connected region of admissible sets around the chosen set; the density of points should not be read as a probability distribution.

\begin{figure}[htbp]
    \centering
    \includegraphics[width=0.8\linewidth]{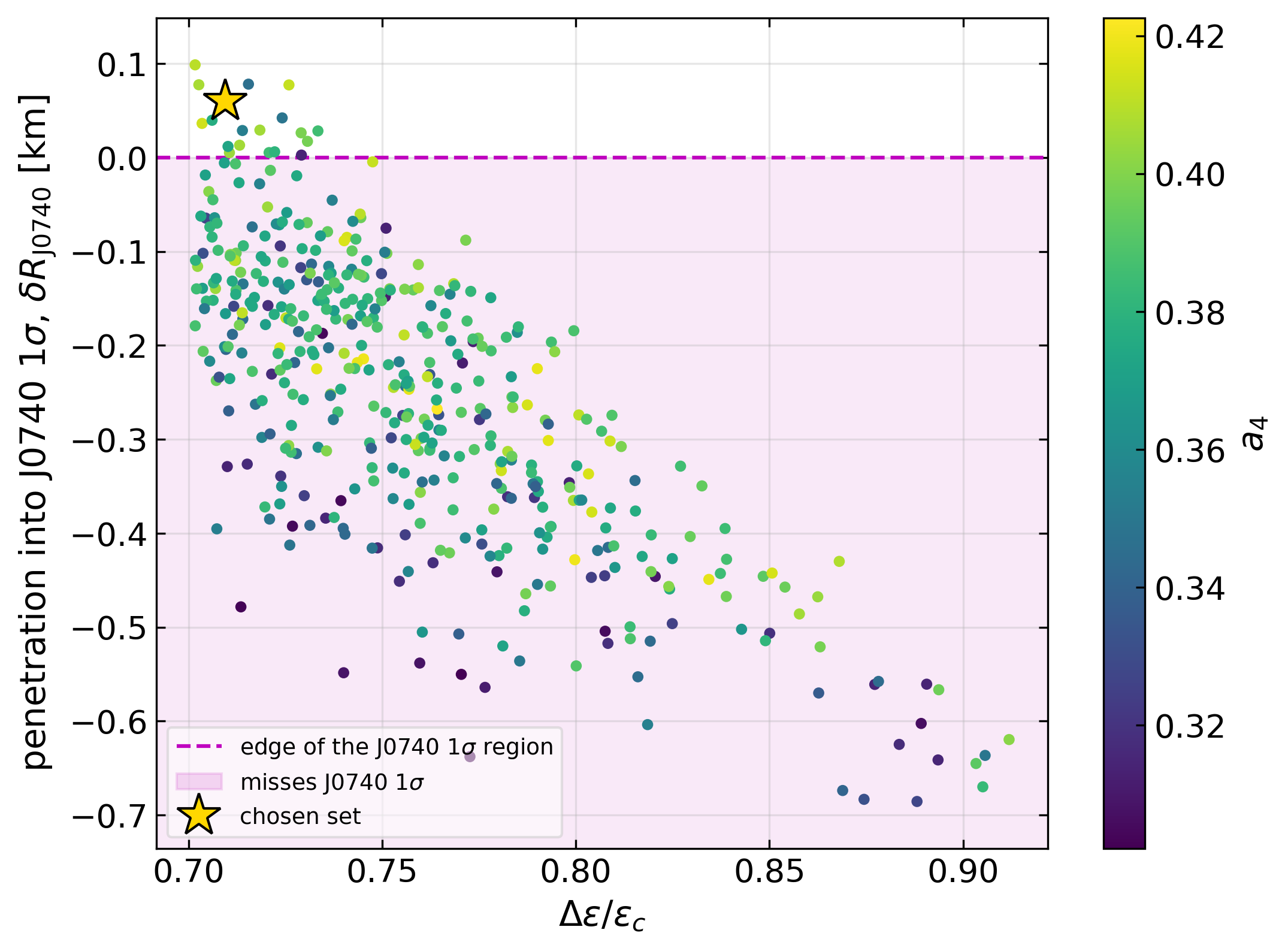}
    \caption{Penetration depth $\delta R_{\rm J0740}$, Eq.~\eqref{eq:penetration}, into the $1\sigma$ region of PSR J0740+6620 versus the energy-density jump $\Delta\varepsilon/\varepsilon_{\rm crit}$ for the 450 admissible sets of the ensemble, colored by $a_4$. For $\delta R_{\rm J0740}>0$, the hybrid branch enters the region; the shaded area ($\delta R_{\rm J0740}<0$) corresponds to branches that miss it. The star marks the chosen set.}
    \label{fig:ps_ens_j0740}
\end{figure}

As Table~\ref{tab:ps_ensemble} shows, the admissible sets cover a considerably wider range than the $\pm4\%$ variations of Sec.~\ref{sec:ps_random}; for $a_4$ and $\mu_1$, they come close to the lower ends of the sampled ranges. Nevertheless, they share common features: their maximum masses lie between $2.00$ and $2.10\,M_\odot$, their energy-density jumps between $\Delta\varepsilon/\varepsilon_{\rm crit}=0.70$ and $0.91$, and their radii $R(2\,M_\odot)$ between $9.94$ and $10.91$~km. Only 18 of the 450 sets ($4\%$) enter the J0740 region. Figure~\ref{fig:ps_ens_j0740} shows the penetration depth, Eq.~\eqref{eq:penetration}, against the jump. The two are strongly anticorrelated (correlation coefficient $-0.75$), and all sets that reach the J0740 region have $\Delta\varepsilon/\varepsilon_{\rm crit}\le0.733$, i.e., they lie just above the Seidov threshold of about $0.70$. All of them enter the region at its small-radius corner, between $1.91$ and $2.00\,M_\odot$, where the $1\sigma$ contour reaches its smallest radii ($10.9$--$11.1$~km). The penetration depth is only weakly correlated with $a_4$ (correlation coefficient $0.3$): whether a set is compatible with PSR J0740+6620 is determined mainly by the strength of the transition rather than by a single parameter.

\begin{table}[H]
\centering
\begin{tabularx}{\textwidth}{CCC}
\toprule
\textbf{Parameter} & \textbf{Range of the random walk} & \textbf{Range of admissible sets} \\
\midrule
$a_4$ & $0.30$--$0.80$ & $0.302$--$0.423$ \\
$\Delta_0$ [MeV] & $20$--$300$ & $25$--$84$ \\
$\mu_0$ [MeV] & $700$--$1150$ & $796$--$930$ \\
$\mu_1$ [MeV] & $1100$--$3500$ & $1110$--$1741$ \\
$k$ & $1.5$--$14$ & $1.7$--$6.7$ \\
$\Delta_C$ [MeV] & $0$--$250$ & $147$--$196$ \\
$\mu_{s1}$ [MeV] & $950$--$2200$ & $958$--$1429$ \\
$W_1$ [MeV] & $80$--$1500$ & $290$--$851$ \\
$\mu_{s2}$ [MeV] & $1250$--$4000$ & $1639$--$2336$ \\
$W_2$ [MeV] & $80$--$2000$ & $621$--$1004$ \\
$B$ [MeV\,fm$^{-3}$] & fixed by $M_{\rm onset}$ & $98.5$--$157.7$ \\
\bottomrule
\end{tabularx}
\caption{Ranges of the random walks through the quark-matter parameter space and the ranges covered by the 450 admissible sets. The bag constant is not sampled but fixed for each set by the required onset mass.}
\label{tab:ps_ensemble}
\end{table}

\begin{figure}[t]
    \centering
    \includegraphics[width=0.85\linewidth]{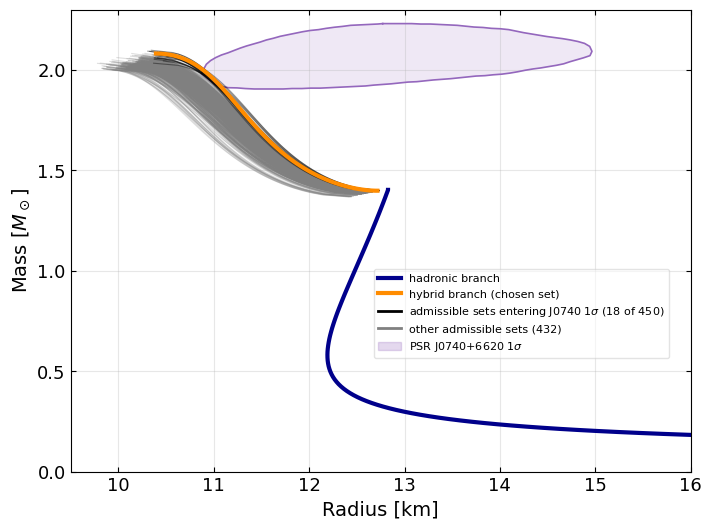}
    \caption{Mass--radius relations of the 450 admissible parameter sets of the ensemble. Black: hybrid branches that enter the $1\sigma$ region of PSR J0740+6620 (18 sets); gray: all others. The hadronic branch (blue) and the hybrid branch of the chosen set (orange) are shown for comparison. The shaded area is the $1\sigma$ region of PSR J0740+6620~\cite{Dittmann:2024mbo}.}
    \label{fig:ps_ens_mr}
\end{figure}

The corresponding mass--radius relations are shown in Fig.~\ref{fig:ps_ens_mr}. All hybrid branches start at the lower end of their twin window, between $1.37$ and $1.40\,M_\odot$, and reach maximum masses of $2.00$--$2.10\,M_\odot$.

Four admissible sets of the ensemble reach deeper into the J0740 region than the chosen set. Two of them lie essentially at the Seidov threshold ($\delta_{\rm S}\le0.001$) and have narrower twin windows, $\Delta M_{\rm twin}\simeq0.003\,M_\odot$ with a radius difference of $0.13$~km at $1.4\,M_\odot$. The third has almost the same switch parameters as the chosen set and practically the same twin configuration ($\Delta M_{\rm twin}\simeq0.005\,M_\odot$, $\Delta R\simeq0.21$~km), so that it represents essentially the same solution. The fourth fulfills all constraints with larger margins ($\delta_{\rm S}=0.024$, $\Delta M_{\rm twin}\simeq0.006\,M_\odot$), but its gap deviates from the non-local form, Eq.~\eqref{eq:gaussian_gap}, by $0.98$~MeV (root mean square), compared with $0.58$~MeV for the chosen set. None of these sets therefore offers a qualitative improvement: in all cases the twin window remains below $0.006\,M_\odot$.

% New subsection of Sec. 6 (Parameter-Space Analysis): insert before the Summary subsection.
% Replace \cite{XXX} by the reference that gives Delta = 50-150 MeV, and eq:seidov_margin_n by your label of Eq. (6.4).

\subsection{\textbf{Comparison with a Constant Gap}}
\label{sec:constant_gap}

\begin{figure}[H]
\centering
\includegraphics[width=0.8\textwidth]{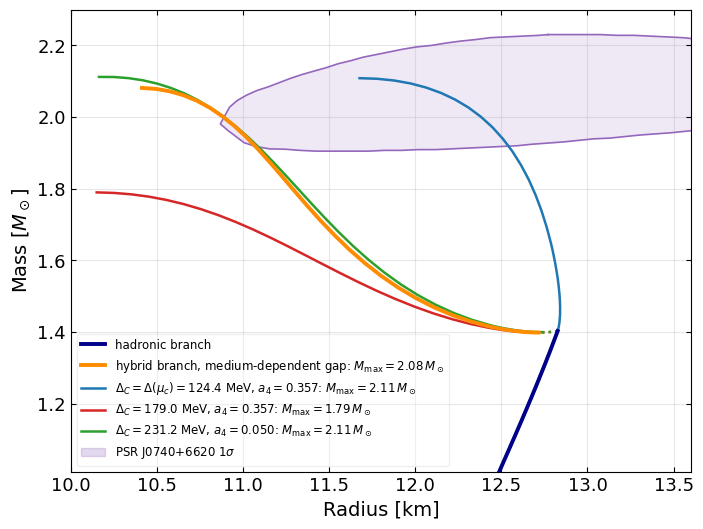}
\caption{Mass--radius relations for the chosen set (hadronic branch - dark blue, hybrid branch - orange) and for three sets with a constant gap, $\Delta(\mu_B)=\Delta_C$: $\Delta_C=\Delta(\mu_c)$ with $a_4$ and $B$ of the chosen set (blue), $\Delta_C=\Delta_C^{\min}$ for the same $a_4$ (red), and $\Delta_C=\Delta_C^{\min}$ for $a_4=0.050$ (green). For the constant-gap sets, $B$ is readjusted so that the quark core appears at the same transition point as for the chosen set. The shaded region is the $1\sigma$ region of PSR J0740+6620~\cite{Dittmann:2024mbo}.}
\label{fig:constant_gap_MR}
\end{figure}

To assess the role of the medium dependence, we repeat the analysis for a constant gap, $\Delta(\mu_B)=\Delta_C$ for all $\mu_B$, as in the original ABPR model~\cite{Alford:2004pf}. The free parameters are then $a_4$, $\Delta_C$, and $B$, and $B$ is again readjusted so that the quark core appears at the same transition point $(\mu_c,P_c,\varepsilon_{\rm crit})$ as for the chosen set. By Eq.~(\ref{eq:seidov_nB}), the Seidov criterion then depends only on the baryon density of quark matter at the transition. For the chosen set, $n_B(\mu_c)=0.5625~\mathrm{fm^{-3}}$ consists of $0.245~\mathrm{fm^{-3}}$ from the $a_4$ term, $0.152~\mathrm{fm^{-3}}$ from the term proportional to $\Delta^2$, and $0.165~\mathrm{fm^{-3}}$ from the term containing $d\Delta/d\mu_B$, since at the transition the gap, $\Delta(\mu_c)=124.4$~MeV, still rises with $d\Delta/d\mu_B=0.12$. For a constant gap the last term is absent. With $\Delta_C=\Delta(\mu_c)$ and the same $a_4$ and $B$, the pressure at the transition is unchanged, but $n_B(\mu_c)=0.397~\mathrm{fm^{-3}}$, so that $\Delta\varepsilon/\varepsilon_{\rm crit}=0.17$ and $\delta_{\rm S}=-0.53$. The hybrid branch is then connected to the hadronic one, and no twins appear (blue curve in Fig.~\ref{fig:constant_gap_MR}).

\begin{figure}[H]
\centering
\includegraphics[width=0.8\textwidth]{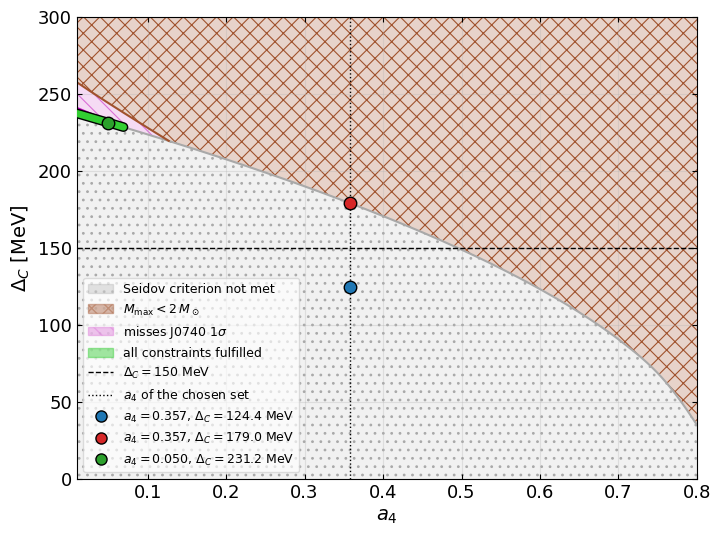}
\caption{Constraints on a constant gap in the $(a_4,\Delta_C)$ plane, with $B$ readjusted for every set so that the quark core appears at the same transition point as for the chosen set. The colors are the same as in the previous figures: gray, Seidov criterion not met; brown, $M_{\max}<2\,M_\odot$; pink, the hybrid branch misses the $1\sigma$ region of PSR J0740+6620. All conditions are fulfilled only in the narrow green region marked by the thick green line. The dashed line marks $\Delta_C=150$~MeV, the dotted line marks the $a_4$ of the chosen set, and the circles mark the three constant-gap sets of Fig.~\ref{fig:constant_gap_MR}.}
\label{fig:constant_gap_map}
\end{figure}

To fulfill the Seidov criterion with a constant gap, the $\Delta^2$ term alone has to provide the required density. This requires a larger gap, and with it a larger bag constant to keep the transition point fixed. Figure~\ref{fig:constant_gap_map} shows the resulting constraints in the $(a_4,\Delta_C)$ plane. The Seidov criterion is fulfilled above a line $\Delta_C^{\min}(a_4)$, which decreases from $237$~MeV at $a_4=0.01$ to $35$~MeV at $a_4=0.80$. For the $a_4$ of the chosen set, $\Delta_C^{\min}=179.0$~MeV and $B=199.2~\mathrm{MeV\,fm^{-3}}$; this set gives twins at $1.4\,M_\odot$, but its maximum mass is only $1.79\,M_\odot$ (red curve in Fig.~\ref{fig:constant_gap_MR}). For fixed $a_4$, $M_{\max}$ decreases when $\Delta_C$ is increased beyond $\Delta_C^{\min}$, so the largest maximum mass compatible with twins at $1.4\,M_\odot$ is obtained on this line. A maximum mass of at least $2\,M_\odot$ is reached only for $a_4<0.127$, which requires $\Delta_C\ge219$~MeV, and the hybrid branch enters the $1\sigma$ region of PSR J0740+6620 only for $a_4<0.069$, which requires $\Delta_C\ge228$~MeV. All conditions (C1)--(C6) are therefore fulfilled only in a narrow strip just above $\Delta_C^{\min}$, at most $4$~MeV wide. For example, $a_4=0.050$, $\Delta_C=231.2$~MeV, and $B=258.2~\mathrm{MeV\,fm^{-3}}$ give $M_{\max}=2.11\,M_\odot$ and $\delta R_{\rm J0740}=0.07$~km. The mass--radius relation of this set is almost identical to that of the chosen set (green curve in Fig.~\ref{fig:constant_gap_MR}).

Twins at $1.4\,M_\odot$ together with $M_{\max}\ge2\,M_\odot$ and PSR J0740+6620 are therefore not specific to a medium-dependent gap. With a constant gap, however, they require $\Delta_C\ge228$~MeV, well above the range of $100$--$150$~MeV to which neutron-star phenomenology constrains the effective constant gap of the ABPR model~\cite{Blaschke:2022egm}. The medium-dependent gap of the chosen set stays within this range: $\Delta(\mu_c)=124.4$~MeV, and its maximum is $139.1$~MeV at $\mu_B\approx1.4$~GeV. Conversely, if the constant gap is restricted to $\Delta_C\le150$~MeV, twins at $1.4\,M_\odot$ require $a_4\gtrsim0.49$, and the maximum mass is then at most $1.71\,M_\odot$.

In addition, the constant gap requires $a_4\lesssim0.07$. Interpreted through the lowest-order relation $a_4=1-2\alpha_s/\pi$, this would correspond to $\alpha_s\approx1.5$; since already $a_4=0.357$ of the chosen set corresponds to $\alpha_s\approx1.0$, $a_4$ is to be regarded as an effective parameter in both cases. For $a_4\lesssim0.07$, however, the $\mu_B^4$ term contributes less than $7\%$ of its free-quark value, and the quark-matter EoS is dominated by the pairing term and the bag constant. 

%% In the third paragraph of "Comparison with a Constant Gap", replace the sentence
%%   "Moreover, for a constant gap $c_s^2=(4a_4\mu_B^2+72\Delta_C^2)/(12a_4\mu_B^2+72\Delta_C^2)$ exceeds $1/3$ ... from perturbative QCD~\cite{Kurkela:2009gj,Fraga:2013qra}."
%% by:

\begin{figure}[H]
\centering
\includegraphics[width=0.75\textwidth]{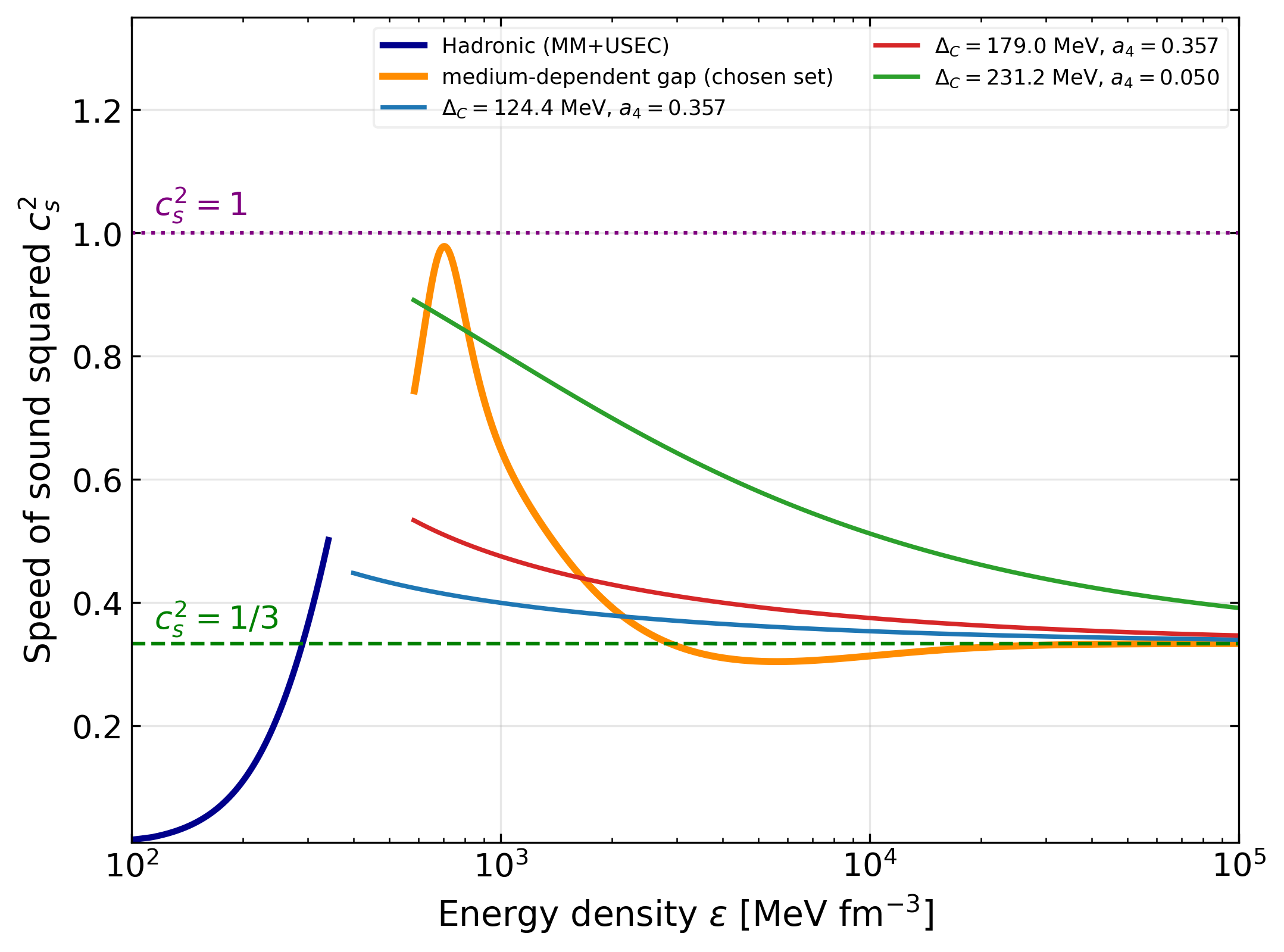}
\caption{Squared speed of sound as a function of the energy density for the chosen set (dark orange) and for the three constant-gap sets of Fig.~\ref{fig:constant_gap_MR}. The hadronic part (dark blue) is the same for all sets. The dashed and dotted lines mark the conformal limit $c_s^2=1/3$ and the causal limit $c_s^2=1$.}
\label{fig:constant_gap_cs2}
\end{figure}

The speed of sound also behaves differently, as shown in Fig.~\ref{fig:constant_gap_cs2}. For a constant gap, $c_s^2=(4a_4\mu_B^2+72\Delta_C^2)/(12a_4\mu_B^2+72\Delta_C^2)$ is largest at the transition and decreases monotonically, approaching the conformal limit $1/3$ from above. For the chosen set, $c_s^2$ first rises to its maximum of $0.978$, then falls below $1/3$, and approaches $1/3$ from below.

\subsection{\textbf{Summary of the Parameter-Space Analysis}}
\label{sec:ps_summary}

The twin-star solution is not an isolated point in parameter space, but the region in which it exists is narrow: only $5\%$ of random $\pm4\%$ variations of all parameters fulfill all constraints. The bag constant fixes the twin mass and has to be tuned to about $0.1~\mathrm{MeV\,fm^{-3}}$; the effect of the other parameters on the onset mass can be compensated by readjusting it. With the twin mass fixed, the allowed region is bounded by the Seidov criterion and causality on one side and by PSR J0740+6620 on the other, since a larger jump, which the Seidov criterion requires, makes the hybrid stars more compact. All admissible sets of our ensemble that reach the J0740 region have $\Delta\varepsilon/\varepsilon_{\rm crit}\le0.73$, compared with the threshold of $0.70$. Mass twins at $1.4\,M_\odot$ that are compatible with PSR J0740+6620 therefore require a first-order transition that is only slightly stronger than the Seidov threshold, while the $2\,M_\odot$ constraint is not limiting near the chosen set. A constant gap fulfills all constraints only for an unrealistically large gap and a very small $a_4$ (Sec.~\ref{sec:constant_gap}).

\section{Discussion and Conclusions}
\label{sec:conclusions}

We have investigated a hybrid equation of state in which the diquark pairing gap of the ABPR quark-matter model depends on the baryon chemical potential. The gap is composed of a soft, a stiff, and an asymptotic branch that are joined by two smooth switch functions, so that the pairing contribution can evolve across the density range relevant for compact-star interiors: it rises after the onset of quark matter, saturates at intermediate densities, and is suppressed at high density. This chemical-potential dependence should be interpreted as an effective medium-dependent parameter of the ABPR model that mimics the behavior of diquark pairing, rather than as a pairing gap obtained from a self-consistent microscopic gap equation. Its functional form is motivated by its close agreement with the effective pairing gap of the non-local treatment of Blaschke et al.~\cite{Blaschke:2022egm}, which it follows closely for a Gaussian cut-off $\Lambda_0=632.3$~MeV (Fig.~\ref{fig:gap_comparison}). The hadronic phase is described by the meta-model supplemented by the universal symmetry-energy contribution, which reproduces DD2 neutron-star matter to within about 1~MeV up to $2\,n_0$, together with the SLy4 crust.

For the parameter set of Table~\ref{tab:quark_parameters}, quark matter appears through a strong first-order phase transition, in which the baryon density jumps from $2.31\,n_0$ to $3.75\,n_0$. The energy-density jump slightly exceeds the Seidov threshold, $\Delta\varepsilon/\varepsilon_{\rm crit}=0.7094$ compared with $0.7016$, so that the appearance of a quark core destabilizes the stellar sequence, and stability is restored on a disconnected hybrid branch. The overlap of the hadronic and hybrid branches gives rise to mass twins in the window $1.3983\le M/M_\odot\le1.4025$, with a radius difference of $0.19$~km at $1.4\,M_\odot$. The hybrid branch reaches a maximum mass of $2.081\,M_\odot$. This is made possible by a pronounced maximum of the squared speed of sound, $c_s^2\simeq0.978$ at $4.41\,n_0$, which results from the crossover from the soft to the stiff branch of the gap, while at high density $c_s^2$ approaches the conformal limit from below, as expected from perturbative QCD~\cite{Kurkela:2009gj,Annala:2019puf,Ivanytskyi:2024zip}. The resulting sequence enters the $1\sigma$ region of PSR J0740+6620~\cite{Dittmann:2024mbo}, lies away from the regions excluded by GW170817~\cite{PhysRevLett.120.172703,Bauswein:2017vtn}, and falls into the $1\sigma$ regions of the NICER measurements of PSR J0030+0451, PSR J0437$-$4715, and PSR J0614$-$3329~\cite{Miller:2019cac,Miller:2025qfq,Miller:2026vpr}, all of which have been discussed as possible twin-star candidates~\cite{Li:2024sft,Ayriyan:2026goq}.

The twin configurations, however, occupy a very narrow mass interval, $\Delta M_{\rm twin}\simeq0.004\,M_\odot$, and their radius difference is much smaller than the uncertainties of current radius measurements. Narrow twin windows are a common outcome when twin stars have to coexist with massive and comparatively large neutron stars. Li, Sedrakian, and Alford~\cite{Li:2021sxb} found that twin stars remain compatible with the NICER radius of PSR J0740+6620 available at that time and with the PREX-II measurement of the neutron skin~\cite{PREX:2021umo}, but only within narrow domains, $\Delta M_{\rm twin}\lesssim0.05\,M_\odot$ and $\Delta R_{\rm twin}\sim1$~km. In their analysis, the large radius of PSR J0740+6620 required a high speed of sound in quark matter, and models with $c_s^2\lesssim0.6$ fell outside the NICER result. In their later analysis of updated NICER data~\cite{Li:2024sft}, twin stars around $1.4\,M_\odot$ were obtained as an explanation for the different radii inferred for PSR J0030+0451 and PSR J0437$-$4715, with hybrid branches that pass through the $2\sigma$ regions of PSR J0437$-$4715 and PSR J0740+6620. Our model shows the same tension. Twins at $1.4\,M_\odot$ require a strong transition, while PSR J0740+6620 requires stiff quark matter immediately above it. In the present model both are achieved only with a speed of sound close to the causal limit and a jump just above the Seidov threshold, and even then the hybrid branch enters the $1\sigma$ region of PSR J0740+6620 by only $0.06$~km.

The parameter-space analysis of Sec.~\ref{sec:param_space} shows how restrictive this combination of requirements is. Our results therefore depend on a narrow range of parameter values and change considerably under small changes of the parameters. The bag constant has to be fixed to within about $0.1~\mathrm{MeV\,fm^{-3}}$ to keep the twins at $1.4\,M_\odot$. For a fixed twin mass, a decrease of $\Delta_C$, $\mu_1$, or $a_4$ by $1\%$ is sufficient to violate the Seidov criterion and thus to remove the twins, an increase of $\mu_1$ by $1\%$ violates causality, and $R(2\,M_\odot)$ changes by up to $57$~m, which is comparable to the penetration depth of $60$~m into the J0740 region. Only $5\%$ of the random $\pm4\%$ variations of all parameters fulfill all constraints, and only $4\%$ of the admissible sets of the wider random walks reach the J0740 region; all of them have $\Delta\varepsilon/\varepsilon_{\rm crit}\le0.733$, i.e., they lie just above the Seidov threshold of about $0.70$. The same holds for the gap: for fixed remaining gap parameters, all constraints are fulfilled only for $630\lesssim\Lambda_0\lesssim636$~MeV. The chosen set should therefore be regarded as a representative member of a narrow allowed region rather than as a robust prediction; none of the admissible sets yields a twin window larger than $0.006\,M_\odot$.

These results show that a medium-dependent effective pairing parameter in the ABPR model can provide a phenomenological mechanism for a third family of compact stars and the associated mass twins. At the same time, they reflect the long-standing tension between the softening required for a sufficiently strong first-order transition and the stiffness required to support massive compact stars. In the present model, the medium dependence of the gap reconciles the two with a gap in the expected range: at the transition the gap is still moderate but rises steeply, so that the pairing term contributes little to the pressure but about $30\%$ of the baryon density of quark matter, which pushes the jump above the Seidov threshold, and the subsequent rise towards the stiff branch provides the stiffness needed for $2\,M_\odot$. A constant gap fulfills the same constraints only with $\Delta_C\ge228$~MeV and $a_4\lesssim0.07$ (Sec.~\ref{sec:constant_gap}). Obtaining twin stars near $1.4\,M_\odot$ together with the $2\,M_\odot$ and PSR J0740+6620 constraints, however, remains possible only in a small part of the parameter space, as also found by Li, Sedrakian, and Alford~\cite{Li:2024sft,Li:2021sxb}.

A recent Bayesian analysis of hybrid equations of state with color-flavor-locked quark matter described by a non-local chiral quark model~\cite{Ayriyan:2025rub} found that hybrid stars are favored over purely hadronic ones by the observational data; among its equations of state, those with a large energy-density jump fulfill the Seidov criterion and give rise to twin configurations.

The sensitivity of our results points to the main limitation of the present parameterization: the pairing gap is the only medium-dependent quantity, while $a_4$ and $B$ are constants. A single function therefore has to control both the strength of the transition and the stiffness of quark matter above it. A more robust description could be obtained with a medium-dependent coefficient $a_4$, reflecting the running of the strong coupling in perturbative QCD~\cite{Blaschke:2022egm,Kurkela:2009gj,Fraga:2013qra}, and a medium-dependent bag constant. This would allow the conditions at the transition and the stiffness at higher densities to be adjusted more independently, and it may widen the region of parameter space in which twins at $1.4\,M_\odot$ and compatibility with PSR J0740+6620 coexist, as well as the twin window itself. This extension, together with a microscopic determination of the density dependence of the pairing gap, as in Refs.~\cite{Blaschke:2022egm,Maslov:2026wuf}, and a statistical analysis of the parameter space against the observational constraints, will be the subject of further studies. The present study can therefore serve as a basis for such investigations.

\vspace{6pt}

\authorcontributions{Conceptualization, D.R. and D.B.; methodology, D.R. and D.B.;
software, D.R.; validation, D.R. and D.B.; formal analysis, D.R.;
investigation, D.R.; data curation, D.R.; writing---original draft
preparation, D.R.; writing---review and editing, D.R. and D.B.;
visualization, D.R.; supervision, D.B. All authors have read and
agreed to the published version of the manuscript.}

\funding{This research received no external funding.}

\dataavailability{The data supporting the findings of this study, including the equation-of-state tables and the mass--radius sequences, are available from the corresponding author upon reasonable request.}

\acknowledgments{The authors sincerely thank Dr. A. Ayriyan for providing the tabulated SLy4 equation of state used to construct the low-density crustal extension of the present equation of state. We also thank Dr. O. Ivanytskyi for providing the data used for the pQCD and astrophysical constraints presented in Fig.~\ref{fig:cs2_asymptotic}.}

\conflictsofinterest{The authors declare no conflicts of interest.}

\reftitle{References}
\label{References}

%\bibliography{references}

\end{document}